%% file: main.tex
\documentclass[letterpaper, 11pt]{article}

\usepackage{macros}

\title{A Good Way to Find Good Hypotheses}

\author{
  Anders Aamand \\
  Rice University
  \and
  Maryam Aliakbarpour \\
  Rice University
  \and
  Justin Y. Chen \\
  MIT
  \and
  Sandeep Silwal \\
  UW-Madison
  \and
  Ria Stevens \\
  Rice University
  \and 
  Liang-Yu Zou \\
  Aarhus University
}

\date{}

\begin{document}

\maketitle
\thispagestyle{empty}
\begin{abstract}
    \input{00-abstract}
\end{abstract}

\clearpage
\pagenumbering{arabic}


\section{Introduction}
\label{sec:intro}
\input{01-intro}

\section{Technical Overview}
\label{sec:tech}
\input{02-tech}

\section{Preliminaries}
\label{sec:prelim}
\input{03-prelim}

\section{Proper Hypothesis Selection}
\label{sec:proper}
\input{04-proper}

\section{Black-Box Reduction to Mixtures}
\label{sec:mixture}
\input{05-mixture}

\section{Improper Hypothesis Selection}
\label{sec:improper}
\input{06-improper}

\clearpage
\bibliographystyle{alpha}
\bibliography{references, additional_references, project_references}

\clearpage

\appendix
\section{AI Methodology}
\label{sec:ai}
\input{appendix/ai}

\section{Both Samples and Density Queries are Needed}\label{appendix:both}
Our computational model allows sampling from the $h_i$'s, as well as evaluating their densities on any domain element, both in constant time. In this section, we give simple arguments showing that \emph{both} of these resources, samples \emph{and} density queries, are necessary for efficient proper hypothesis selection. We only need two hypotheses $h_1$ and $h_2$ in the arguments below and all distributions are discrete in this section. We also only consider the proper guarantee and provide a sketch of the (standard) ideas for simplicity.

\paragraph{Density evaluations are necessary.} We first show that only having sample access to the $h_i$ is insufficient if we want domain size independent sample complexity (recall the sample complexity is how many samples we take from $p$) and domain size independent running time.

Suppose each $h_i$ is uniform on a randomly chosen (disjoint) half of the domain. Pick $p$ to be one of the $h_i$ randomly. We must identify the correct $h_i$ to obtain any constant factor approximation. But without any collisions among the samples (due to samples from $p$ or the $h_i$'s), this is clearly impossible by standard birthday paradox arguments. Thus, $\Omega(\sqrt{|\XX|})$samples across $p$ and the $h_i$'s are required. Note that having density queries breaks this lower bound since evaluating the density of the $h_i$ on even one sample from $p$ automatically solves the problem. This argument is standard, see \cite{CanonneSurvey20}.

\paragraph{Samples from $h_i$ are necessary.} We now show that density queries alone also do not suffice. Let $N$ be a parameter that is $\Theta(\sqrt{|\XX|})$. Let $\XX_1, \XX_2, \XX_3 \subset \XX$ be randomly chosen disjoint subsets of the domain of size $3N, 4N,$ and $1$ respectively. 

The distribution $p$ assigns mass $1/2$ to each of $\XX_1$ and $\XX_2$, uniformly within each set. To define $h_1$, distribute $12/25$ fraction of the total mass uniformly on $\XX_1$, $12/25$ fraction of the mass uniformly on $\XX_2$, and the remaining $1/25$ of the mass gets assigned to $\XX_3$. For $h_2$, distribute $9/25$ fraction of the total mass uniformly on $\XX_1$ and $16/25$ fraction of the total mass on $\XX_2$. 

A simple calculation shows that, for sufficiently small constant additive error, $h_1$ is the right answer for a factor of $3$ approximation (of course we will randomize the label of $h_1$ and $h_2$).

Note that at a sample $x$ from $p$, the pair of density values $(h_1(x),h_2(x))$ is either $\left(\frac{4}{25N},\frac{3}{25N}\right)$ or $\left(\frac{3}{25N},\frac{4}{25N}\right)$, with each choice equally likely, regardless of whether the labels of the hypotheses were swapped (due to how we assigned the probability mass of $p$). Now suppose the algorithm takes at most $s$ samples and density queries in total. Again by the birthday paradox, the probability of any collision among the samples from $p$ is $O(s^2/N)$. Moreover, since the support of the $h_i$ consists of only $O(N)$ randomly chosen elements, the probability that any density query at a previously unseen element hits the support is $O(sN/|\XX|)$. A standard coupling argument now shows that, except with probability $O(s^2/N + sN/|\XX|)$, the algorithm's transcript agrees with a simulated transcript that returns uniform indices and uniformly chosen (of the above two) density answer pairs when a sample from $p$ is requested, and zero at any other density queries to the $h_i$ (on unsampled elements), regardless of how we label the two hypotheses. Thus, if $s=o(\sqrt{N})$, a correct algorithm cannot succeed with a large constant probability, as desired. This readily implies polynomial in $|\XX|$ samples from $p$ or  polynomial in $|\XX|$ density queries to $h_i$ are needed, as desired. 

If we have sample access to the $h_i$, then note that with constantly many samples, we can identify $h_1$ since it places a constant probability mass on $\XX_3$.

\section{Finding Weighted Quantiles in Linear Time}
\label{sec:find-weighted-quantile}
\input{appendix/find_weighted_quantile}

\section{Missing Proofs}
\label{sec:missing-proofs}
\input{appendix/missing_proofs}

\end{document}

%% file: 00-abstract.tex
In the hypothesis selection problem, we are given (sample and density) access to a finite set of `known' hypotheses $\mathcal{H}=\{h_1,\ldots,h_n\}$, and samples from an unknown distribution $p$, all over a possibly
infinite domain $\mathcal{X}$. The goal is to output a distribution $q$ whose
total variation distance to $p$ is comparable to that of the best
hypothesis in $\mathcal{H}$, while minimizing the number of samples used from $p$: letting $\mathsf{OPT}=\min_i\mathrm{TV}(p, h_i)$, we seek a guarantee of
$\mathrm{TV}(p,q)\le C\cdot\mathsf{OPT}+\varepsilon$ with probability at least $1-\delta$.

It is known that the optimal approximation factors are $3$ when $q \in \mathcal{H}$ (proper), $3-2/n$ when $q$ is a mixture of the hypotheses,
and $2$ when $q$ is unconstrained (improper) \cite{BousquetKS19, aamand26a}, all with $\tilde{\Theta}(\varepsilon^{-2}\log(n/\delta))$ samples required from $p$. 
The computational efficiency of algorithms achieving these results is in a puzzling state of affairs.
For proper selection, the fastest algorithms (with near-linear dependence on $n$) have \emph{polynomial} dependence on $1/\delta$, and standard boosting tricks incur $C > 3$. For improper selection, prior algorithms have running times that scale with $|\mathcal{X}|$, rendering them useless for real-valued distributions.

We present algorithms achieving all three optimal approximation factors using the optimal $O(\varepsilon^{-2}\log(n/\delta))$ samples from $p$ and near linear running time $O(n\varepsilon^{-2}\log(n/\delta))$. In the improper setting, our output is an efficient sampler for $q$, where each sample takes domain independent running time and no further samples from $p$. The three results are achieved by a common approach which uses multiplicative weights to maintain a set of (unnormalized) densities $\rho$ which, on average, are at a similar distance to the hypotheses $\mathcal{H}$ as $p$.
\\

\noindent \textbf{AI Disclosure:} All of the original proofs of these results are due to OpenAI's Codex using GPT-6 Astra, and the authors have written the paper in their own words. See \cref{sec:ai}.

%% file: 01-intro.tex
Hypothesis selection describes a very simple learning problem: there are $n$ ``known" hypotheses\footnote{We describe what `known' means and the computational model shortly.} $\mathcal{H} = \{h_1, h_2, \ldots, h_n\}$, and an unknown hypothesis $p$, which is not necessarily in $\mathcal{H}$, all over a common domain $\XX$.  Given samples from $p$, the goal is to output a distribution $q$ that is nearly as close to $p$ as the \emph{best} hypothesis in $\mathcal{H}$ in total-variation distance. More precisely, for an approximation factor $C \ge 1$, error parameter $\eps > 0$, and failure probability $\delta$, the output $q$ should satisfy
\begin{equation}\label{eq:intro_hypothesis_selection}
  \TV{p}{q}
  \leq
  C \cdot\OPT+\eps,
  \;
  \text{where }
  \OPT=\min_{i\in[n]}\TV{p}{h_i},
\end{equation}
with probability at least $1-\delta$. We make no assumption about $|\XX|$ and in particular it could be infinite. There are three natural choices for the output $q$, with increasing flexibility and power. A \emph{proper} algorithm must return one of the hypotheses in $\mathcal{H}$.
A \emph{mixture} algorithm returns a mixture
$q=\sum_{i=1}^n \alpha_i h_i$, with non-negative weights $\alpha_i$ summing to one. Finally, an \emph{improper} algorithm may return \emph{any} distribution $q$ over $\XX$. 

A priori, it seems that obtaining a small approximation factor in all of the above three settings could be statistically difficult for large $|\XX|$, since it is well known that learning a distribution $p$ up to $\eps$ total-variation distance requires $\Omega(|\XX|/\eps^2)$ samples from $p$ \cite{canonne2020short}. However, one surprisingly nice property of the hypothesis selection problem is that \emph{domain size independent} sample complexity is possible for all three of the above guarantees (proper, mixture, and improper). Thus, these three settings can be viewed as relaxations of learning $p$, since we are only competing with the best hypothesis in $\mathcal{H}$.

Indeed, the seminal works of Yatracos, Devroye and Lugosi~\cite{Yatracos85, DevroyeL96, DevroyeL97} (see also Devroye and Lugosi~\cite{DevroyeL01}) give a proper algorithm
with approximation factor $C = 3$ using $O(\log(n/\delta)/\eps^2)$ samples from $p$. Using the same number of samples, recent work by \cite{aamand26a} gives approximation $C = 3-2/n$ for outputting mixtures. For the improper guarantee, Bousquet, Kane, and Moran~\cite{BousquetKS19}
established that factor $2$ is achievable, and
a follow-up work \cite{BousquetBKEM21} improved the sample complexity to $\widetilde{O}(\log(n/\delta)/\eps^2)$. The sample complexities are independent of the domain size and show that the three different `relaxations' for learning $p$ (only with respect to $\mathcal{H}$) display a statistically distinct behavior than outright learning $p$. These guarantees also make hypothesis selection a useful tool in learning theory via the cover method\footnote{A popular approach for learning over a class of distributions is to run hypothesis selection over a net of the class, also called a cover. This has been useful in learning structured distributions and we refer to the survey \cite{Diakonikolas:2016}. In this paper we do not focus on any particular family of distributions.}, and in various incarnations, hypothesis selection has been the subject of significant study in prior works~\cite{DevroyeL96, DevroyeL97, DevroyeL01, MahalanabisS08, AcharyaJOS14, SureshOAJ14, ChanDSS14, daskalakisG14, AcharyaDOS17, AcharyaFJOS18, BousquetKS19, Bun0SW19, Gopi0KNWZ20, BousquetBKEM21, AamandCNSV23, aliakbarpourBS23, aamand2024statistical, aliakbarpourBS24, ASSW25, KPRW25}.

The approximation results are known to be essentially optimal: achieving all of these approximations in their respective settings requires $\Omega(\log(n)/\eps^2)$ samples, and achieving any smaller constants for the approximation factors requires sample complexity that \emph{scales polynomially with the domain size} \cite{BousquetKS19, aamand26a}.

While the \emph{statistical complexity} of hypothesis selection is now well understood, the picture becomes opaque when we also consider \emph{computational complexity}. Additionally requiring computational efficiency introduces a number of very puzzling questions about how \emph{fast} one can obtain the above three statistically optimal guarantees. To precisely discuss running time, we need to specify how the
distributions in $\mathcal{H}$ are accessed (for $p$ we only have sample access). We use the following natural model in the paper.
We consider $p, h_1, \ldots, h_n$ to be densities with respect to a common measure $\mu$.
We can draw a sample
from $p$ or any $h_i$ in constant time, and we can evaluate
$h_i(x)$ at any $x\in\XX$ in constant time\footnote{We give simple examples in \cref{appendix:both} showing that both sample and density access to the $h_i$ are necessary for efficient hypothesis selection.} (see \cref{sec:prelim} for the formal model). 
Each of the three natural types of outputs had unresolved questions about the computational complexity of fast hypothesis selection which we review below.

\paragraph{Proper output with high probability.}
The first question concerns the proper output where we must  return a hypothesis in $\mathcal{H}$. Ideally, we would like the running time to be nearly linear in $n$, while obtaining the optimal approximation factor and sample complexity. Surprisingly, this was unresolved when the failure probability $\delta$ can be very small. The following was a question identified in the line of work studying computationally efficient proper selection \cite{MahalanabisS08, daskalakisG14, AcharyaJOS14, AcharyaFJOS18, aliakbarpourBS24, aamand26a}.

\begin{introquestion}
\textbf{Question 1 (Proper output).}
Is there a proper algorithm that, with probability at least
$1-\delta$, returns $\hout\in\mathcal{H}$ satisfying
\[
  \TV{p}{\hout}\leq 3\OPT+\eps,
\]
using $O(\eps^{-2}\log(n/\delta))$ samples from $p$ and
$\widetilde{O}(n\eps^{-2}\log(1/\delta))$ time?
\end{introquestion}

Mahalanabis and \v{S}tefankovi\v{c}~\cite{MahalanabisS08} gave an algorithm with
the optimal approximation factor and running time
$O(n^2\eps^{-2}\log(n/\delta))$. 
{Daskalakis and Kamath~\cite{daskalakisG14} improved the running time and obtained nearly
linear dependence on $n$, but required that an upper bound on $\OPT$ is known and achieved a large approximation factor, $C=512$. 
Later, Acharya et al.~\cite{AcharyaJOS14, AcharyaFJOS18} gave nearly-linear time algorithms for unknown $\OPT$ with approximation factor $C=9$.
Aliakbarpour, Bun, and Smith~\cite{aliakbarpourBS24} improved the approximation factor to the optimal factor of $3$, but required a polynomial dependence on $1/\delta$ in the runtime. \cite{aamand26a} later improved the $\delta$ dependence, but were still stuck with a $\text{poly}(1/\delta)$ dependence.}

This polynomial dependence on the failure probability $\delta$ is quite \emph{unusual} in randomized algorithms. Typically, a constant success probability can be amplified
by $O(\log(1/\delta))$ independent repetitions. Here, however, choosing a good output
among the repetitions is itself another hypothesis selection problem! At best, we can apply a $3$-approximate algorithm on the returned hypotheses of the independent repetitions, but this loses another factor of $3$ and only guarantees a $9$-approximation
\cite{aliakbarpourBS24}. Thus standard amplification tricks, which we take for granted in randomized algorithms, cannot guarantee the optimal approximation. Moreover, the approaches used in the recent line of works obtaining near linear in $n$ runtime~\cite{aliakbarpourBS24, aamand26a} seem to be fundamentally stuck with a $\text{poly}(1/\delta)$ dependence, necessitating a new approach (we discuss this bottleneck in \cref{sec:prior_high}). 

\paragraph{Mixture output in nearly linear time.}
Allowing mixtures gives the algorithm more `power' than the proper setting, since it can output from a larger collection of distributions. This additional power was highlighted by Mahalanabis and \v{S}tefankovi\v{c}~\cite{MahalanabisS08} for the case of two hypotheses where they showed that a mixture can achieve factor $C = 2$. This is interesting since the approximation $3$ lower bound for a proper output holds even with just two
hypotheses~\cite{BousquetKS19,aamand26a}. For general $n$, \cite{aamand26a} gave an algorithm which generalized the approach of \cite{MahalanabisS08} and obtained the optimal approximation factor $3 - 2/n$ with running time $O(n^2\eps^{-2}\log(n/\delta))$, leaving the question of whether a linear in $n$ dependence is possible. 

\begin{introquestion}
\textbf{Question 2 (Mixture output).}
Can we compute non-negative weights $\alpha_1,\ldots,\alpha_n$
summing to one such that, with probability at least
$1-\delta$,
\[
  \TV{p}{\sum_{i=1}^n \alpha_i \cdot h_i}
  \leq
  \left(3-\frac{2}{n}\right)\OPT+\eps,
\]
using $O(\eps^{-2}\log(n/\delta))$ samples from $p$ and
$\widetilde{O}(n\eps^{-2}\log(1/\delta))$ time?
\end{introquestion}

\paragraph{Improper output without domain dependence.}
Allowing an improper output is the most powerful of the three outputs. Here, a series of works by ~\cite{BousquetKS19, BousquetBKEM21} gave the optimal factor of $2$ approximation with (nearly) statistically optimal sample complexity. However, their algorithms require optimizing over distributions over $\XX$.
On finite domains, their algorithms suffer from running
time polynomial in $|\XX|$ (we discuss their approach in more detail in \cref{sec:prior_improper}). Therefore, these statistically nearly optimal results (with domain independent sample complexity) do not give an efficient (or even finite running time) algorithm, even in the density-query model (even though the two prior outputs, in the proper and mixture setting, \emph{can} be found optimally for infinite domains!). Thus we have an unsatisfactory state of affairs: statistically, we can learn a hypothesis relative to a finite class $\mathcal{H}$ regardless of the domain size up to the optimal factor of $2$, but the computational cost of obtaining the best approximation still depends on the domain size.

However, to address this gap, we have to deal with a subtle representation issue. What should an ``efficient'' improper algorithm actually output? Of course we cannot hope to explicitly output or represent an arbitrary distribution over large or infinite domains $\XX$ (this would again require a domain dependent running time). On the other hand, to realize the full power of an improper output, we know that we cannot simply output a hypothesis in $\mathcal{H}$ or a mixture (which are two natural outputs that can be described in a domain independent manner). We propose that a natural alternative is to output an efficient \emph{sampler} for
the improper output $q$, which should not require any additional samples from $p$, where efficient means sampling can happen in time independent of $|\XX|$. This allows us to access $q$ in a meaningful way, without requiring us to enumerate over the domain. 

\begin{introquestion}
\textbf{Question 3 (Improper output).}
Is there an algorithm that uses
$O(\eps^{-2}\log(n/\delta))$ samples from $p$ and outputs
a sampler for a distribution $q$ such that, with
probability at least $1-\delta$,
\[
  \TV{p}{q}\leq 2\OPT+\eps?
\]
Can both the construction time and the running time of the sampler be polynomial in
$n$, $1/\eps$, and $\log(1/\delta)$, with no dependence
on the size of $\XX$ and no further sample access to $p$?
\end{introquestion}

\paragraph{Main Results}
Our main results answer the above three questions. First we give a proper algorithm, \cref{alg:proper}, with optimal approximation factor and sample complexity, with near linear in $n$ running time and a $\log(1/\delta)$ dependency, answering the first question.

\begin{restatable}[Proper Guarantee]{thm}{proper}
    \label{thm:proper}
    There exists an algorithm that takes $s = O(\eps^{-2}\log \p{n / \delta})$ samples from $p$, runs in $O(n \eps^{-2} \log(n/\delta))$ time
    and outputs $\hout \in \HH$ such that, with probability at least $1-\delta$, we have
    \begin{equation}
        \TV{\hout}{p} \leq 3\OPT + \eps.
    \end{equation}
\end{restatable}

As explained in \cref{sec:scores_and_proxies}, a simple post-processing of \cref{thm:proper} implies the optimal mixture approximation of $3-2/n$ using the same sample complexity from $p$ and the total running time as in \cref{thm:proper}, answering the second question.

Our next main guarantee is for the improper output, answering the third question. The algorithm is given by \cref{alg:improper-proxy,alg:rejection-sampling}.

\begin{restatable}[Improper Guarantee]{thm}{improper}
    \label{thm:improper}
    There exists an algorithm that takes $s = O(\eps^{-2}\log \p{n / \delta})$ samples from $p$, runs in $O(n \eps^{-2} \log(n/\delta))$ time
    and outputs a sampler for a distribution $q$ such that with probability at least $1-\delta$, we have
    \begin{equation}
        \TV{q}{p} \leq 2\OPT + \eps.
    \end{equation}
    Drawing each sample from $q$ takes $O(n\eps^{-1}\log(1/\eps))$ time and uses no further samples from $p$.
\end{restatable}

Interestingly, all three of our guarantees (proper, mixtures, and improper) follow from a unified viewpoint, which we motivate in the following \cref{sec:tech}.

\paragraph{Note on concurrent work of \cite{KST26}.}
In concurrent and independent work, Kale, Shaeiri, and Talwar present the same optimal guarantee for improper hypothesis selection: a $2\mathrm{OPT}+\varepsilon$ approximation with probability $1-\delta$, using $O(\varepsilon^{-2}\log(n/\delta))$ samples from $p$ and running time independent of the domain size. Both algorithms use the multiplicative weights algorithm applied to unnormalized densities, defined by pointwise weighted quantiles (these concepts are introduced and defined in the technical overview section below).
We also present results on optimal proper and mixture guarantees using the same set of techniques while their work solely focuses on improper hypothesis selection.

{
There are also computational differences between the two works for the improper selection. Both algorithms sample from the hypotheses, but ours evaluates their densities, whereas theirs requires only pointwise comparisons. Our construction takes $O(n\varepsilon^{-2}\log(n/\delta))$ time while their implementation takes $(O((n\varepsilon^{-2}+\varepsilon^{-4}\log(1/\varepsilon))\log(n/\delta))$ time. After construction, their sampler has  cost independent of $n$ for fixed $\varepsilon$, while our sampler takes $O(n\varepsilon^{-1}\log(1/\varepsilon))$ time per draw. Note that neither of the samplers require any further samples from $p$.
}

{
\paragraph{Note on related manuscript of \cite{zou2026hypothesis}.}
This work subsumes a preprint containing some of the results presented herein by Zou (one of the authors of this paper).
}

%% file: 02-tech.tex
We start the technical overview in \cref{sec:scores_and_proxies} by discussing two fundamental objects that are central to all our algorithms and results: \emph{scores} and \emph{proxies}. Intuitively, we can think of scores as approximations of the true underlying total-variation distances, but which we can actually efficiently maintain. \footnote{note that accurate total variation distance estimation requires $\Omega(|\XX|)$ samples as well \cite{CanonneSurvey20}} It turns out that much of the prior work on algorithmic hypothesis selection can be viewed as working with different notions of scores, which we review when discussing the bottleneck of prior approaches for obtaining a proper output with high probability in \cref{sec:prior_high}.

Proxies are simply non-negative integrable functions without any total `mass' constraint, generalizing the notion of a distribution. These will help us efficiently approximate distributions, without having a running time that depends on the underlying domain size. This point will be explained more in detail when we discuss the bottleneck of prior approaches for an improper output in \cref{sec:prior_improper}.

Together, scores and proxies will help us form a general paradigm for solving hypothesis selection, the foundations of which we lay in \cref{sec:scores_and_proxies}. Finally, we build on these foundations in \cref{techoverview_proper} when we discuss our proper algorithm for \cref{thm:proper}, and discuss the additional modifications needed to obtain our improper algorithm for \cref{thm:improper} in \cref{techoverview_improper}.

\subsection{Scores and Proxies}\label{sec:scores_and_proxies}
Scores $\sigma_1, \ldots, \sigma_n$ serve as our estimates of the unknown distances $\TV{h_i}{p}$.
\begin{definition}[Valid Scores]
\label{def:valid scores}
Given a parameter $\eps > 0$, \textbf{valid scores} satisfy the following guarantees for all $i, j \in [n]$:
\begin{equation}\label{eq:score-underestimation}
    \sigma_i \leq \TV{h_i}{p} + \eps,
\end{equation}
and
\begin{equation}\label{eq:score-triangle-inequality}
    \TV{h_i}{h_j} \leq \sigma_i + \sigma_j + \eps
\end{equation}
The first property is \textbf{underestimation} and the second is \textbf{triangle inequality}.
\end{definition}

Valid scores are desirable since they immediately give an optimal approximation for hypothesis selection in the proper and mixtures setting. Indeed, this observation was already made in prior works in proper selection starting from \cite{MahalanabisS08}, which we describe in more detail in \cref{sec:prior_high}.

\paragraph{Relating Scores to the Proper Guarantee.}
In the proper setting, it suffices to simply output the hypothesis with the smallest score (assuming they are valid): output a hypothesis $\hout$ with score $\sigma_{\text{min}} = \min_{i \in [n]} \sigma_i$ with ties broken arbitrarily.
Let $\hstar$ be a hypothesis which realizes $\TV{\hstar}{p} = \OPT$ and let $\sigma^*$ be its score.
By triangle inequality (property \eqref{eq:score-triangle-inequality}),
\[
\sigma_{\text{min}} + \sigma^* \geq \TV{\hout}{\hstar} - \eps.
\]
Note that $\sigma_{\text{min}} \leq \sigma^*$ since we are choosing the minimum score.
So, the LHS is upper bounded by $2\sigma^*$.
Rearranging the inequality and applying the underestimation property \eqref{eq:score-underestimation},
\[
    \TV{\hout}{\hstar} \leq 2\sigma^* + \eps \leq 2 \OPT + 3\eps.
\]
Applying the triangle inequality with $\TV{\hstar}{p} = \OPT$, we get the desired result:\footnote{In general, we do not care about getting additive error exactly $\eps$, any constant multiple $C \eps$ suffices as we can always set the input parameter to $\eps' = \eps/C$.}
\begin{equation*}
    \TV{\hout}{p} \leq 3\OPT + 3\eps.
\end{equation*}

Thus, we have the following fact, which reduces the proper requirement to the task of just finding valid scores. As we discuss in \cref{sec:prior_high}, the above calculation was already implicit in many prior works, going back to \cite{Yatracos85, DevroyeL01, MahalanabisS08}. The main challenge for us will be to compute valid scores \emph{fast}, which we detail in \cref{techoverview_proper}.
\begin{fact}\label{lem:proper-from-scores}
Given a set of valid scores $\sigma_1, \ldots, \sigma_n$, there exists an algorithm running in time $O(n)$ which deterministically selects a hypothesis achieving the optimal proper guarantee.
\end{fact}

\paragraph{A Direct Corollary for Mixtures.} A set of valid scores also immediately implies the optimal mixture guarantee, and this connection was already implicit in \cite{aamand26a}. See \cref{sec:mixture} for the reduction. We note here that our main contribution for the mixture result is not this existing machinery, but rather showing that the scores $\sigma_i$ imply the optimal mixture result in an almost black-box way. Beyond unifying the proper and the mixture result under one umbrella, one especially nice consequence is the ability to output the mixture weights $\alpha$ \emph{fast} (in near linear time), rather than the quadratic time required in \cite{aamand26a}, which used the same notion of scores as in the prior work on proper selection from \cite{MahalanabisS08}, described in \cref{sec:prior_high}.

\paragraph{Proxies for the Improper Guarantee.}
However, in the improper setting, scores themselves do not necessarily yield the final solution as we also need to output a distribution $q$. This motivates the notion of a proxy $\rho$ which is a nonnegative integrable density (not necessarily corresponding to a distribution).
Let $m(\rho)=\int \rho\,d\mu$ be the mass of the proxy.
To explain the use of proxies, we first need to generalize TV distance beyond distributions.

\begin{definition}[Generalized TV Distance]\label{def:tv}
For two nonnegative integrable densities $f, g$, we define the \emph{generalized total variation distance} as
\[
    \TV{f}{g} = \frac{1}{2} \int \abs{f - g} d\mu = \frac{1}{2} \|f - g\|_1.
\]
This is equivalent to the standard notion of total variation distance when $f, g$ are probability densities.
We will sometimes use the equivalent formulation:
\[
\TV{f}{g}
= \frac{1}{2}\int f + g - 2\min(f,g) d\mu 
= \frac{1}{2}\p{\|f\|_1 + \|g\|_1} - \|\min(f,g)\|_1.
\]
\end{definition}
We simply use ``TV distance'' to refer to this generalization going forward.

Proxies and scores are intimately related to each other. Given a proxy $\rho$, it naturally specifies a set of scores with $\sigma_i = \TV{h_i}{\rho}$.
Note that such scores satisfy triangle inequality (\cref{eq:score-triangle-inequality}) by default:
\[
\sigma_i + \sigma_j = \TV{h_i}{\rho} + \TV{h_j}{\rho} \geq \TV{h_i}{h_j}.
\]
Therefore, to get valid scores, it suffices to find a proxy that leads to underestimation (\cref{eq:score-underestimation}).
Namely, the goal is to find $\rho$ such that:
\begin{equation}\label{eq:proxy-dist-bnd}
    \sigma_i = \TV{h_i}{\rho} \leq \TV{h_i}{p} + \eps.
\end{equation}

As we discuss later in \cref{sec:prior_improper} when we discuss the bottlenecks of the prior (domain dependent) algorithm for the improper selection, this generalization to a non-negative integrable density here has a significant impact on the computational complexity. The main idea, which we will revisit, is that dropping the mass constraint allows us to optimize for a proxy $\rho$ by thinking of each domain element independently. 

Now before we discuss our main technical contributions in \cref{techoverview_proper} (the proper guarantee) and \cref{techoverview_improper} (the improper guarantee), we discuss prior barriers in addition to highlighting the technical challenges our approach needs to overcome. 
We begin with a discussion on prior barriers for settling our first question of high-probability proper selection. This next section also highlights how the natural notions of scores already appeared in prior works.

\subsection{Prior barriers to obtaining a high-probability proper output.}\label{sec:prior_high}

We now review prior approaches for the proper guarantee, which can be viewed through the lens of scores, starting with the minimum distance estimates of
\cite{Yatracos85, DevroyeL01,MahalanabisS08} to the nearly linear-time algorithms
of \cite{aliakbarpourBS24,aamand26a}.
We state how prior works constructed their scores, then explain why
the \emph{filtering} strategies of the recent works encounter a
bottleneck for small $\delta$. For simplicity, we ignore estimation errors and additive $\eps$ terms.

The Scheff\'e set
$S_{ij}=\{x:h_i(x)>h_j(x)\}$ (for a pair $i < j$) witnesses the total variation distance 
$\TV{h_i}{h_j}$.\footnote{Later we generalize
this definition to functions in  \cref{def:scheffe}. } Let $p(S)$ be the probability mass distribution $p$ assigns to a set $S$. A Scheff\'e \emph{comparison} examines the probabilities that
$h_i$, $h_j$, and $p$ assign to the Scheff\'e set $S_{ij}$. These works define the \emph{semi-distance} and the corresponding
score by
\[
    d(i,j)=\left|h_i(S_{ij})-p(S_{ij})\right|,
    \qquad
    \sigma_i=\max_{j\ne i}d(i,j).
\]
Let $\hstar$ be an optimal hypothesis.
Since $S_{ii^*}$ witnesses $\TV{h_i}{h_{i^*}}$ and
$\left|h_{i^*}(S_{ii^*})-p(S_{ii^*})\right|\le\OPT$, we have
\begin{equation}\label{eq:prior-scheffe-bound}
    \TV{h_i}{p}
    \le \TV{h_i}{h_{i^*}}+\OPT
    \le d(i,i^*)+2\OPT.
\end{equation}
The scores $\sigma_i$ also satisfy the conditions of valid scores in \cref{def:valid scores}.
First, $\sigma_i\le\TV{h_i}{p}$ by the definition of total variation.
Second, since $S_{ij}$ witnesses $\TV{h_i}{h_j}$,
\[
    \TV{h_i}{h_j}
    =\left|h_i(S_{ij})-h_j(S_{ij})\right|
    \le d(i,j)+d(j,i)
    \le \sigma_i+\sigma_j,
\]
which proves the two properties of \cref{def:valid scores}. This definition of scores underlies the idea behind the quadratic-time modified minimum
distance estimate of \cite{MahalanabisS08}. In this case, directly computing all the semi-distances to compute this notion of score involves quadratic time (in particular quadratically many Scheff\'e comparisons), even though the number of samples from $p$ is optimal.

The recent algorithms of \cite{aliakbarpourBS24,aamand26a} seek
the same proper guarantee while computing far fewer comparisons. Since we ultimately use a (conceptually and technically) different algorithm for our proper guarantee (see \cref{techoverview_proper}), we only briefly highlight where these past approaches have a bottleneck.

The idea is clearest in \cite{aliakbarpourBS24}.
Rather than computing each score as defined above in full, their algorithm maintains
a \emph{partial score}: the maximum comparison value seen so far
for that hypothesis.
A partial score can be misleadingly small simply because an
informative comparison has not yet been made.
Comparing $h_i$ against $h_j$ updates the partial score of $h_i$
to the maximum of its current value and $d(i,j)$.
The algorithm therefore searches for a hypothesis $h_j$ for which
these updates substantially raise the partial scores of many
other hypotheses. This is the basis of their filtering step, which stops when no hypothesis can update the partial scores of more than a $\Theta(\delta)$ fraction of the hypotheses. At this point in the algorithm, \cite{aliakbarpourBS24} show that returning a random hypothesis from the set of hypotheses with the smallest current partial scores fails with probability less than $\Theta(\delta)$. However, checking if this condition is met can already require $\Omega(1/\delta)$ comparisons. The approach in \cite{aamand26a} is conceptually similar and their running time therefore also suffers a polynomial dependence on $1/\delta$ (though it improves on several factors compared to prior work).\footnote{Intriguingly, \cite{aamand26a} show that filtering strategies can circumvent this barrier if the numerical value of $\OPT$ is given as input.}

\subsection{Why prior improper algorithms depend on the domain size.}\label{sec:prior_improper}
We now review the geometric approach of \cite{BousquetKS19}, which is
further developed in \cite{BousquetBKEM21}. These works obtain the optimal improper approximation factor of $2$
with sample complexity independent of the domain size, with
\cite{BousquetBKEM21} achieving near-optimal sample complexity (they achieve the optimal sample complexity $O(\eps^{-2} \log n)$ up to $O(\log \log n)$ factors).
However, their approach at a high level involves optimization over
distributions on the entire domain.
We explain where this introduces a dependence on the domain size
in the running time. For simplicity, suppose that $\XX$ is finite but possibly very large.

The starting point is that it suffices to construct a probability distribution $q$ satisfying
\[
    \TV{q}{h_i}\le \TV{p}{h_i}+\eps
    \qquad\text{for every }i\in[n].
\]
Indeed, applying the triangle inequality using the optimal
hypothesis gives
\[
    \TV{q}{p}
    \le \TV{q}{\hstar}+\TV{\hstar}{p}
    \le 2\OPT+\eps.
\]
Thus, the goal is to find a distribution whose distances to all
the hypotheses are simultaneously no larger than those of $p$,
up to a small additive error. The adaptive algorithms of \cite{BousquetKS19, BousquetBKEM21} work toward this
goal using scores, which we again denote by $\sigma_i$, satisfying
$\sigma_i\le\TV{p}{h_i}$.
They seek scores for which there exists a probability distribution
$q$ satisfying $\TV{q}{h_i}\le\sigma_i$ for every $i$.
To isolate the computational issue, suppose that we are given
such scores for free, together with the promise that these
constraints are feasible.
Even with this information, we still need to construct $q$.
Written explicitly, this requires finding probabilities $q(x)$
satisfying
\[
\begin{aligned}
    q(x)&\ge0 &&\text{for every }x\in\XX,\\
    \sum_{x\in\XX}q(x)&=1,\\
    \TV{q}{h_i} &\le \sigma_i  &&\text{for every }i\in[n].
\end{aligned}
\]
(Note that this optimization can be naturally expressed as a linear program over $\XX$ using the fact that total variation distance is one half of the $\ell_1$ distance). In particular, the optimization above defines a probability value for every $x \in \XX$. It is clear that the running time of this direct approach scales with the domain size, even when all the scores are known. The later work of \cite{BousquetBKEM21} optimizes the score finding task of \cite{BousquetKS19}
more carefully and substantially improves the sample complexity,
but the optimization step remains the same.

One way to see the bottleneck of this approach is to consider a weighted
version of their objectives:
\[
    \min_{\substack{q(x)\ge0\\ \sum_x q(x)=1}}
    \sum_{i=1}^n w_i\,\TV{q}{h_i},
    \qquad w_i\ge0,\quad \sum_i w_i=1.
\]
Although there are only $n$ weights $w_i$, the optimization is still
over distributions on $\XX$.
However, if we drop the normalization constraint $\sum_x q(x) = 1$, the objective \emph{separates}
over domain elements. Indeed, at each $x$, the solution turns out to be a weighted median
of $h_1(x),\ldots,h_n(x)$, but the resulting nonnegative function $q$ need not be a valid probability distribution. One can check that simply normalizing it is not sufficient and can increase its distances to the hypotheses and lose the desired factor of $2$, and additional ideas are needed, which we discuss in the next sections. 

\subsection{New Result in the Proper/Mixtures Setting}\label{techoverview_proper}

In Section~\ref{sec:proper}, we give an algorithm for finding scores satisfying \cref{def:valid scores} in time $O\p{n \eps^{-2} \log(n / \delta)}$ and with $O\p{ \eps^{-2} \log(n / \delta)}$ samples.
This, in turn, yields optimal approximation factors for the proper and mixtures settings in the same samples and time.
Here we sketch the main technical ideas behind this algorithm. 


We depart from prior work in the proper setting which derived scores from pairwise Scheff\'e sets between pairs of distributions.
Instead, we adopt the idea of optimizing proxies which is akin to prior work in the improper setting~\cite{BousquetKS19, BousquetBKEM21}.
We construct a series of proxy densities $\set{\rho^t}_{t=1}^T$ (for $T$ to be defined later). We score each hypothesis by its average distance to these proxies:
\begin{equation}
    \sigma_i = \frac{1}{T}\sum_{t=1}^T \TV{h_i}{\rho^t}.
\end{equation}
For these scores to be \textit{valid}, we need the average distance of each hypothesis to the proxies to be small. More generally, we want to enforce:
\begin{equation}
\label{eqn:proper-proxyTV-constraint}
    \frac{1}{T}\sum_{t=1}^T \TV{h_i}{\rho^t} \leq \TV{h_i}{p} + \eps.
\end{equation}
We accomplish this using a multiplicative weights update (MWU) in a similar style to MWU for solving linear programs~\cite{arora_mwu}. In each round $t$, we maintain a set of weights $\Wtil_i^t$ that represent, at a high level, whether each hypothesis is closer to $\rho^t$ or to $p$. We construct each proxy to be the weighted center of the hypotheses. Then, each update attempts to identify the hypotheses that are closer to $p$ than to $\rho^t$, and moves the weighted center towards those hypotheses by upweighting them. The weights are updated by setting $W_i^{t+1} := W_i^t \exp(-\eta \hat\ell_i^t)$ for a learning rate $\eta$ and an empirical loss function $\hat\ell_i^t$---the variables $\Wtil_i^t$ are these weights normalized to sum to $1$ across $i \in [n]$.

To design the losses, we cannot calculate the distance between the hypotheses and the target exactly. Instead, we compare the masses of $\rho^t$ and $p$ on the Scheff\'e set of $h_i$ and $\rho^t$. Employing Scheff\'e sets, we can choose the loss $\hat{\ell}_i^t$ such that it is in expectation bounded as:
\begin{equation}
    \ell_i^t = \Ex{\hat{\ell}_i^t} \leq \TV{h_i}{p} - \TV{h_i}{\rho^t}.
\end{equation}
One useful intuition for how we can design these losses is to note that the \textit{Scheff\'e function} $S_i^t$ (which is $1$ when $h_i(x)>\rho^t(x)$ and $0$ when $h_i(x)<\rho^t(x)$) gives an exact expression for
$\TV{h_i}{\rho^t}$ (see \cref{sec:prelim} for a detailed overview of Scheff\'e functions and their properties):
\[
    \TV{h_i}{\rho^t}
    =\int (h_i-\rho^t)S_i^t\,d\mu
      +\frac{m(\rho^t)-1}{2}.
\]
Using the same function gives a lower bound on $\TV{h_i}{p}$:
\[
    \TV{h_i}{p}
    \geq \int (h_i-p)S_i^t\,d\mu.
\]
Thus, we design our loss estimator so that its expectation is the
difference between this lower bound and the exact proxy distance:
\begin{align*}
    \ell_i^t
    &=\int (h_i-p)S_i^t\,d\mu
      -\int (h_i-\rho^t)S_i^t\,d\mu
      -\frac{m(\rho^t)-1}{2}\\
    &=-\int p S_i^t\,d\mu
      +\int \rho^t S_i^t\,d\mu
      -\frac{m(\rho^t)-1}{2}\\
    &\leq \TV{h_i}{p}-\TV{h_i}{\rho^t}.
\end{align*}
If $\rho^t$ was a normalized density corresponding to a distribution, we could draw a sample $Y^t \sim p$ and $Z^t \sim \rho^t$, and the following would be an unbiased estimator of the loss which we can calculate as a simple function of the samples:
\[
    \hat{\ell}_i^t = - S_i^t(Y^t) + S_i^t(Z^t).
\]
Since $\rho^t$ can be an unnormalized density, we instead use importance sampling to estimate the expectation-like integral of $S_i^t$ over $\rho^t$. Draw $X^t \sim \nu$ for some reference distribution $\nu$, let $r^t(x) = \rho^t(x)/\nu(x)$ and consider the empirical loss:
\begin{equation}\label{eq:tech-empirical-loss}
    \hat{\ell}_i^t = - S_i^t(Y^t) + r^t(X^t) S_i^t(X^t) + \frac{1-r^t(X^t)}{2}.
\end{equation}

Our goal is to lower bound the time-averaged loss of every hypothesis $i \in [n]$ by $\frac{1}{T} \sum_{t=1}^T \ell_i^t \geq -\eps$. When this is the case, we would have valid scores and be done. 
To this end, we use the regret guarantee of MWU along with Hoeffding concentration to show that this is satisfied with probability $1-\delta$ if (a) for $r^t(x) \leq B$, we set the number of iterations to be
\[
    T = \Theta\p{\frac{B^2 \log(n/\delta)}{\eps^2}},
\]
and (b) we can lower bound the time-averaged weighted sum of empirical losses by:
\begin{equation}\label{eq:tech-weighted-sum}
    \frac{1}{T} \sum_{t=1}^T \dotp{\Wtilvec^t, \ellhatvec^t} \geq -\eps.
\end{equation}
(The bolded variables are the $n$-dimensional vector versions of the non-bold variables.)
This is the main usage of MWU in relating the weighted (empirical) loss to the worst-case loss over all hypotheses to validate the scores for all $h \in \HH$.

How can we show the bound in \cref{eq:tech-weighted-sum} using our choice of empirical loss in \cref{eq:tech-empirical-loss}?
A challenge is that $\hat{\ell}_i^t$ includes terms depending on $S_i^t$ evaluated at two different points $Y^t$ and $X^t$.
We circumvent this by choosing the proxy $\rho^t$ so that $\dotp{\Wtilvec^t, \Svec^t(x)}$ is a constant function across all $x \in \XX$.
In particular, if $\dotp{\Wtilvec^t, \Svec^t(x)} = \lambda$, then \cref{eq:tech-empirical-loss} gives:
\[
\dotp{\Wtilvec^t, \ellhatvec^t} = \p{\lambda - \frac{1}{2}}\p{r^t(X^t) - 1}.
\]
Setting $\lambda = 1/2$ will mean that the weighted sum of empirical losses in \cref{eq:tech-weighted-sum} is identically $0$.
The choice of $\rho^t$ which corresponds to having $\dotp{\Wtilvec^t, \Svec^t(x)}$ be a constant function is the weighted $\lambda$-quantile with $\lambda=1/2$ corresponding to the \textbf{weighted median}.
In particular, we pointwise set $\rho^t(x)$ to be such that the sum of $\Wtil_i^t$ for $\{i : h_i(x) > \rho^t(x)\}$ is equal to $1/2$.\footnote{Exact equality as stated may not be possible due to the discrete nature of the weights $\Wtil_i^t$. It can be achieved by allowing the Scheff\'e function to take on values in [0,1] at points where $\rho^t(x) = h_i(x)$ to smoothly interpolate the weights. See \cref{fig:weighted-median} for a visualization.}
If the weights were uniform, this would exactly be the median of the values $\{h_1(x), \ldots, h_n(x)\}$.

In fact, the weighted median $\rho^t$ satisfies many nice properties.
\begin{itemize}
\item It is a natural proxy as the weighted median is a ``center'' in that it solves the optimization problem:
\[
    \min_{\rho} \sum_{i=1}^n \Wtil_i \cdot \TV{h_i}{\rho}.
\]
\item We can evaluate $\rho^t(x)$ at any point $x \in \XX$ in $O(n)$ time using linear-time median finding.
\item Take $\hmix^t$ to be the mixture of the hypotheses according to the weights $\Wtilvec^t$. Then, $\rho^t \leq 2\hmix^t$ since half of the total weight belongs to hypotheses with mass greater than the weighted median $\rho^t$. So, we can use $\nu^t=\hmix^t$ as the reference distribution for importance sampling and use $T=\Theta(\eps^{-2}\log(n/\delta))$.
\end{itemize}
These properties combine to give us the results for the proper and mixtures setting.

\subsection{New Result in the Improper Setting}\label{techoverview_improper}
The proxy $\rho$ from the proper setting need not be a probability
distribution, since its total mass may differ
from one. To obtain an improper output, we must round $\rho$ to a
distribution $q$. This can be done at a cost
of
\[
    \TV{\rho}{q}\leq \frac{|m(\rho)-1|}{2}
\]
by triangle inequality.
Our previous bounds do not account for this additional cost, so
rounding may lose the desired factor-$2$ guarantee.

We therefore strengthen the requirements on $\rho$ to
\begin{equation}\label{eq:modified-constraint}
    \TV{h_i}{\rho}+\frac{|m(\rho)-1|}{2}
    \leq \TV{h_i}{p}+\eps
    \qquad\text{for every }i\in[n].
\end{equation}
These constraints leave enough room to pay for rounding: applying
the triangle inequality through the optimal hypothesis $\hstar$ gives
\[
    \TV{q}{p}
    \leq \TV{q}{\rho}+\TV{\rho}{\hstar}+\TV{\hstar}{p}
    \leq 2\OPT+\eps.
\]

To fit these requirements into the MWU framework, we split each
absolute-value constraint into two inequalities:
\[
\begin{aligned}
    A_i(\rho)
    &:= \TV{h_i}{\rho}-\TV{h_i}{p}
        -\frac{m(\rho)-1}{2}
    \leq \eps,\\
    B_i(\rho)
    &:= \TV{h_i}{\rho}-\TV{h_i}{p}
        +\frac{m(\rho)-1}{2}
    \leq \eps.
\end{aligned}
\]
Our goal is now to satisfy these $2n$ constraints simultaneously.

As in the proper setting, we seek sample-based losses $\ell_{i,A}^t$ and $\ell_{i,B}^t$ whose conditional
expectations satisfy
\[
    \ell_{i,A}^t=\Ex[t]{\hat\ell_{i,A}^t}
    \leq \TV{h_i}{p}-\TV{h_i}{\rho^t}
        +\frac{m(\rho^t)-1}{2},
\]
and with a corresponding bound for $\ell_{i,B}^t$. If we can then lower bound the weighted average losses by $-O(\eps)$, a similar MWU argument to the proper setting\footnote{We have less control over the losses in the improper setting, so we will need a more powerful version of MWU that takes not just the ranges of the losses (like in Hoeffding's inequality), but their squared sums (like in variance based concentration inequalities like Bernstein).} (and convexity, defining $\bar \rho=\frac{1}{T}\sum_{t=1}^T\rho^t$) implies that the time average of the losses for \emph{every} $i$ is also lower bounded by $-O(\eps)$, as required.

We again use the Scheff\'e function $S_i^t$ between $h_i$ and
$\rho^t$. Applying the same identities as in the proper setting,
we obtain the desired bound by choosing
\begin{align*}
    \ell_{i,A}^t
    &=\int(h_i-p)S_i^t\,d\mu
      -\int(h_i-\rho^t)S_i^t\,d\mu\\
    &=-\int pS_i^t\,d\mu+\int\rho^t S_i^t\,d\mu\\
    &\leq \TV{h_i}{p}-\TV{h_i}{\rho^t}
      +\frac{m(\rho^t)-1}{2}.
\end{align*}
For samples $Y^t\sim p$ and $X^t\sim\nu^t$, where $\nu^t$ is a
suitable reference distribution, this motivates defining the estimator
\[
    \hat\ell_{i,A}^t
    =-S_i^t(Y^t)+r^t(X^t)S_i^t(X^t),
\]
where $r^t(x)$ is the density ratio of $\rho^t$ to $\nu^t$.
Similarly, for constraints of type B, we define
\[
    \hat\ell_{i,B}^t
    =1-S_i^t(Y^t)-r^t(X^t)\bigl(1-S_i^t(X^t)\bigr).
\]
By importance sampling, both estimators are unbiased:
$\Ex[t]{\hat\ell_{i,A}^t}=\ell_{i,A}^t$ and
$\Ex[t]{\hat\ell_{i,B}^t}=\ell_{i,B}^t$.

As in the proper setting, we aim to make the weighted sum of
empirical losses zero in each round. Let
$\Wtil_{i,A}^t,\Wtil_{i,B}^t$ be the normalized MWU weights on
the $2n$ constraints, and write
\[
    \Wtil_i^t=\Wtil_{i,A}^t+\Wtil_{i,B}^t,
    \qquad
    a^t=\sum_i\Wtil_{i,A}^t.
\]
Thus, the total weight on constraints of type B is $1-a^t$.

We again achieve this by choosing the proxy $\rho^t$ so that the
weighted sum of the Scheff\'e functions is constant across all
$x\in\XX$. Essentially, we require
\[
    \sum_i\Wtil_i^t S_i^t(x)=1-a^t
    \qquad\text{for every }x\in\XX.
\]
With this choice, the weighted empirical loss becomes
\begin{align*}
    \sum_i\left(
        \Wtil_{i,A}^t\hat\ell_{i,A}^t
        +\Wtil_{i,B}^t\hat\ell_{i,B}^t
    \right)
    &=(1-a^t)\bigl(r^t(X^t)-1\bigr)\\
    &\quad +(1-a^t)\bigl(1-r^t(X^t)\bigr)=0.
\end{align*}
The corresponding choice of $\rho^t$ is the pointwise weighted
$a^t$-quantile of the hypotheses, using weights $\Wtil_i^t$.

\paragraph{Rejection sampling}
The above discussion lets us implicitly construct a function $\rho$ such that an appropriate rounding of $\rho$ to a probability distribution would give the desired $2\OPT+\eps$ approximation. We can only access $\rho$ through density queries, but we can use the fact that we have a reference distribution that upper bounds $\rho$ to rejection sample from $\rho/\|\rho\|_1$ which is a $2\OPT+\eps$ approximation. The number of trials we need to take depends on the mass of $\rho$. In particular, if the mass of $\rho$ is tiny, we would need a lot of trials for rejection sampling to work. However, this only happens if the mass of $\rho$ is tiny, say $<\eps$, but then the satisfied constraints on $A_i(\rho)$ ensures that we can round to \textit{any} distribution. Thus, if rejection sampling fails after roughly $\tilde O(1/\eps)$ trials, we can just output any domain element, e.g., a sample from $h_1$.

%% file: 03-prelim.tex
Throughout, we use $\log(x)$ to be the natural logarithm.

\paragraph{Distribution Access and Computational Model:}
On the domain $\XX$, we represent the hypotheses by their probability densities $h_1, \ldots, h_n$ and the target distribution by its density $p$. We assume constant time access to drawing a sample from any $h_i$ or evaluating $h_i(x)$ for any $x \in \XX$. We also assume constant time access to drawing a sample from $p$. The sample complexity $s$ refers to the number of samples an algorithm takes from $p$, and we seek to minimize $s$. All densities are with respect to a common measure $\mu$.

\subsection{Scheff\'e Functions}

Computing (approximate) scores and finding good proxies requires estimation of TV distances $\sigma_i = \TV{h_i}{\rho}$ as well as $\TV{h_i}{p}$ (in order to assert underestimation is achieved as in \cref{eq:score-underestimation}).
The standard approach in prior works is to consider statistics which estimate the mass of a distribution which falls in a \emph{Scheff\'e set}~\cite{scheffe1947useful,Yatracos85, DevroyeL01}, named after statistician Henry Scheff\'e. We consider the indicator function of these sets, defined below.
\begin{definition}[Scheff\'e function]\label{def:scheffe}
Given two densities $f,g$ over $\XX$, the corresponding Scheff\'e function $S: \XX \rightarrow [0,1]$ is defined as
\[
S(x) =
\begin{cases}
    1 &\qquad \text{ if } f(x) > g(x) \\
    0 &\qquad \text{ if } f(x) < g(x) \\
\end{cases}.
\]
For $x$ where $f(x) = g(x)$, $S(x)$ may take on arbitrary values in $[0,1]$.
\end{definition}

Scheff\'e functions are closely related to TV distance:
\begin{fact}\label{lem:scheffe-tv}
\[
\TV{f}{g}
= \int fS d\mu - \int gS d\mu + \frac{\|g\|_1 - \|f\|_1}{2}.
\]
\end{fact}
\begin{proof}[Proof of \cref{lem:scheffe-tv}]
\begin{align*}
\TV{f}{g}
&= \frac{1}{2} \int \abs{f - g} d\mu \\
&= \frac{1}{2} \p{\int (f-g) S d\mu + \int (g-f) (1-S) d\mu} \\
&= \int fS d\mu - \int gS d\mu + \frac{\|g\|_1 - \|f\|_1}{2}. \qedhere
\end{align*}
\end{proof}

If $f,g$ are distributions, then
\[
\TV{f}{g} = \Ex[f]{S} - \Ex[g]{S}.
\]
Therefore, a straightforward approach to estimating TV distance is to consider the statistic $S(X) - S(Y)$ where $X \sim f, Y \sim g$.
This is an \emph{unbiased estimate} of $\TV{f}{g}$. Note that this statistic requires sample access to $f,g$ as well as density query access in order to evaluate $S$.
We generalize this to unnormalized densities via importance sampling using the following fact:
\begin{fact}[Unbiased Estimation of TV]\label{lem:scheffe-unbiased}
Consider two nonnegative, integrable densities $f,g$ and their corresponding Scheff\'e function $S$.
Let $\psi, \omega$ be densities of distributions that pointwise upper bound $f,g$ in that there exists constants $C_0, C_1$ such that:
\[
f \leq C_0 \psi \quad \text{ and } \quad g \leq C_1 \omega.
\]
Let $X \sim \psi$, $Y \sim \omega$, and consider the statistic:
\[
Z = \frac{f(X)}{\psi(X)}S(X) - \frac{g(Y)}{\omega(Y)}S(Y) + \frac{1}{2}\p{\frac{g(Y)}{\omega(Y)} - \frac{f(X)}{\psi(X)}}.
\]
Then,
\[
\Ex[X\sim \psi,Y\sim \omega]{Z} = \TV{f}{g}.
\]
\end{fact}

\begin{proof}[Proof of \cref{lem:scheffe-unbiased}]
Without loss of generality, consider the two terms of $Z$ which depend on $X$, the calculation is equivalent for the terms depending on $Y$.
The expectation of the first term is:
\[
\Ex[X \sim \psi]{\frac{f(X)}{\psi(X)}S(X)} = \int f S d\mu.
\]
The expectation of the second term is:
\[
\Ex[X \sim \psi]{\frac{f(X)}{\psi(X)}} = \int f d\mu = \|f\|_1.
\]
Therefore, $\Ex{Z}$ is equal to the characterization of $\TV{f}{g}$ given in \cref{lem:scheffe-tv}.
\end{proof}

\paragraph{What about $\TV{h_i}{p}$?}
We \emph{do not} have density access to $p$ and so cannot evaluate the Scheff\'e function for these two distributions.\footnote{In fact, if we could evaluate the Scheff\'e function, we could easily compute a good approximation of $\TV{h_i}{p}$ for all $i \in [n]$ and the problem would be easily solved.}
In order to certify underestimation from \cref{eq:score-underestimation}, we require only a lower bound on $\TV{h_i}{p}$.
Therefore, it will be useful to consider the following inequality which will allow us to use the Scheff\'e set between $h_i$ and $\rho$ to lower bound $\TV{h_i}{p}$:
\begin{fact}\label{lem:scheffe-lowerbound}
Consider nonnegative, integrable densities $f,g$ and their Scheff\'e function $S$.
Consider another nonnegative, integrable density $p$.
Then,
\[
\TV{f}{p}
\geq \int fS d\mu - \int pS d\mu + \frac{\|p\|_1 - \|f\|_1}{2}.
\]
\end{fact}
\begin{proof}[Proof of \cref{lem:scheffe-lowerbound}]
Let $S^*$ be the Scheff\'e function for $f,p$.
By \cref{lem:scheffe-tv},
\[
\TV{f}{p}
= \int fS^* d\mu - \int pS^* d\mu + \frac{\|p\|_1 - \|f\|_1}{2}.
\]
It suffices to show that:
\[
\int (f - p)S d\mu \leq \int (f - p)S^* d\mu.
\]
Then,
\begin{align*}
\int (f - p)S d\mu
&= \int (f - p)S \cdot \mathbf{1}\{f > p\} d\mu + \int (f - p)S \cdot \mathbf{1}\{f < p\} d\mu \\
&\leq \int (f - p) \cdot \mathbf{1}\{f > p\} d\mu \\
&= \int (f - p)S^* d\mu.
\end{align*}
The inequality comes from the codomain of $S$ being restricted to $[0,1]$ and from the observation that, in the prior step, the first integral contains all positive terms while the second contains all negative terms.
\end{proof}

\subsection{Stochastic Multiplicative Weights Update (MWU)}

The multiplicative weights update method is the following iterative algorithm updating weights $W_i^t$ over items $i \in [n]$ and timesteps $t \in \{1,\ldots, T\}$. Fix a learning rate $\eta > 0$.
\begin{itemize}
    \item $W_i^1 := 1$.
    \item Each round $t \in [T]$, real-valued losses $\ell_i^t$ are observed for all items where the losses may depend arbitrarily on the prior rounds' weights.
    \item $W_i^{t+1} := W_i^{t} \exp(- \eta \cdot \ell_i^t)$.
\end{itemize}

We will consider the normalized weights:
\[
\Wtil_i^t = \frac{W_i^t}{\sum_{j \in [n]} W_j^t}.
\]
We will use the vector notation $\Wtilvec^t = \dotp{\Wtil_1^t, \ldots, \Wtil_n^t}$ and $\ellvec^t = \dotp{\ell_1^t, \ldots, \ell_n^t}$.

MWU enjoys the property that the time-average of the convex combination of losses given by $\Wtil$ is almost as small as the smallest time-averaged loss.
We first state this standard regret guarantee (see Theorem 2.2 of \cite{CesaBianchiLugosi2006book}).
\begin{theorem}[MWU]\label{thm:mwu}
Let $a < b$ be such that $\ell_i^t \in [a,b]$ for all $i \in [n], t \in [T]$. Let $B = b - a$ be the range of the losses.
Then, there exists a constant $C > 0$ such that the weights returned by MWU will satisfy the following inequality for every $i \in [n]$:
\[
\frac{1}{T} \sum_{t=1}^T \p{
\dotp{\Wtilvec^{t}, \ellvec^t} - \ell_i^t
}
\leq
C \p{\frac{\log n}{\eta T} + \eta B^2}.
\]
\end{theorem}

We will use a version where the losses at each round, $\widehat\ell_i^t$ are stochastic (e.g. estimated from samples).
We will use the following stochastic MWU update algorithm.
\begin{itemize}
    \item $W_i^1 := 1$.
    \item Each round $t \in [T]$, a sample is drawn $S_t \sim \DD_t$. Real-valued losses $\hat{\ell_i^t}$ are calculated as a function of $S_t$. Auxiliary statistics $\widehat{y_1^t}, \ldots, \widehat{y_k^t}$ may also be calculated as function of $S_t$. The choice of losses and statistics as well as $\DD_t$ may depend arbitrarily on the history before round $t$.\footnote{The losses and auxiliary statistics may be arbitrarily correlated as they are calculated from a shared sample $S_t$.}
    \item $W_i^{t+1} := W_i^{t} \exp(- \eta \cdot \hat{\ell_i^t})$.
\end{itemize}

For a sequence of random variables $X_1, \ldots, X_T$ constructed iteratively, let $\Ex[t]{X_t}$ be the expectation of $X_t$ conditioned on the history before step $t$.
We let $\ell_i^t = \Ex[t]{\hat{\ell_i^t}}$ and $y_j^t = \Ex[t]{\widehat{y_j^t}}$.

\begin{theorem}[Stochastic MWU]\label{thm:mwu-stochastic}
Consider $B_0, B_1 > 0$ such that all $\hat{\ell_i^t}$ and $\widehat{y_j^t}$ are contained in common fixed intervals of length $B_0$ and $B_1$, respectively.
Consider any $\delta \in (0,1)$.
Then, there exists a constant $C > 0$ such that the following inequalities regarding the outputs of stochastic MWU will all hold with probability $1-\delta$:
\begin{align*}
\frac{1}{T} \sum_{t=1}^T \p{
\dotp{\Wtilvec^{t}, \ellhatvec^t} - \ell_i^t
}
&\leq
C\p{\frac{\log n}{\eta T} + \eta B_0^2 + B_0\sqrt{\frac{\log(n/\delta)}{T}}}
& \text{ for all } i \in [n], \\
\frac{1}{T} \abs{\sum_{t=1}^T \p{\widehat{y_j^t} - y_j^t}}
&\leq
C \cdot B_1\sqrt{\frac{\log(k/\delta)}{T}}
& \text{ for all } j \in [k].
\end{align*}
\end{theorem}
Setting $\eta = \frac{1}{B_0}\sqrt{\frac{\log n}{T}}$ yields a regret bound of $O\p{B_0\sqrt{\frac{\log(n/\delta)}{T}}}.$ For constant $B_0$, to achieve time-averaged regret $\eps$ with probability $1-\delta$, it suffices to run for a number of rounds:
\begin{equation}\label{eq:mwu-rounds}
    T = \Theta\p{\frac{\log(n/\delta)}{\eps^2}}.
\end{equation}
If the number of auxiliary statistics $k = \poly(n)$ and $B_1 = O(1)$, then this asymptotic bound for $T$ also guarantees that the time-averaged deviations of each statistic are also bounded by $\eps$.

The proof of this theorem is a combination of the standard MWU bound (\cref{thm:mwu}) along with the standard Azuma-Hoeffding concentration bound, given below.

\begin{lemma}[Azuma-Hoeffding Concentration (\cite{Azuma1967})]\label{lem:azuma}
Consider an iterative process which produces random variables $X_1, \ldots, X_T$ which are contained in a fixed interval of length $B > 0$. 
Then, for all $a > 0$
\[
\Pr{
\abs{\sum_{t=1}^T \p{X_t - \Ex[t]{X_t}}}
\geq a
}
\leq
2 \exp\p{- \frac{2a^2}{B^2 T}}.
\]
\end{lemma}

The proof is given in \cref{sec:missing-proofs}.

%% file: 04-proper.tex
Using the stochastic MWU framework described in \cref{sec:prelim}, we will iteratively build a sequence of proxy densities $\rho^1, \ldots, \rho^T$.
Let $\sigma_i^t = \TV{h_i}{\rho^t}$.
The scores we consider will be (estimated) time-averages
\[
    \sigma_i =\frac{1}{T} \sum_{t=1}^T \sigma_i^t.
\]
By the convexity of $\TV{h_i}{\rho^t}$,
\[
    \sigma_i \geq \TV{h_i}{\frac{1}{T}\sum_{t=1}^T \rho^t}=\TV{h_i}{\rhobar}.
\]
So, $\sigma_i$ are lower-bounded by scores given by the time-averaged proxy.
Therefore, they trivially satisfy the triangle inequality property (\cref{eq:score-triangle-inequality}). It remains to prove that they satisfy the underestimation property (\cref{eq:score-underestimation}), or that, for all $i \in [n]$:
\[
    \sigma_i\leq \TV{h_i}{p} + \eps.
\]
In this section, we describe how to construct $\rho^t$ such that this property is satisfied.



\subsection{Loss Desiderata}
Before describing our specific choice of proxies $\rho^t$, we will spend some time understanding what we require of the loss function for the MWU algorithm. For now, we make the following assumptions about $\rho^t$. 
Later, we will prove that our choice of proxies satisfies these assumptions. 

\textbf{Proxy Assumptions:}
\begin{enumerate}
    \item Evaluation: For any $x \in \XX$, we can evaluate $\rho^t(x)$.
    \item Reference distribution: There exists a distribution $\nu^t$ and a constant $C$ such that we can sample efficiently from $\nu^t$, and $\rho^t \leq C\nu^t$.
\end{enumerate}

Note that the second assumption is equivalent to assuming that we can estimate integrals about $\rho^t$ via importance sampling with a reference distribution $\nu^t$.

To achieve underestimation, we will choose the loss functions such that their expectations, $\ell_i^t = \Ex{\hat\ell_i^t}$, satisfy the following \textbf{distance-penalty} property:
\begin{equation}\label{eq:distance-penalty}
    \ell_i^t \leq \TV{h_i}{p} - \TV{h_i}{\rho^t} \quad \forall i \in [n], t \in [T].
\end{equation}
Given such a loss, MWU will upweight items where $h_i$ is closer to $p$ than to $\rho^t$.
Note that, perhaps counterintuitively, a positive loss is good as it corresponds to underestimation.
Recall that the stochastic MWU bound with regret bound $\eps$ in \cref{thm:mwu-stochastic} guarantees for all $i \in [n]$, simultaneously with probability $1-\delta$,
\[
\frac{1}{T} \sum_{t=1}^T \p{\dotp{\Wtilvec^{t}, \ellhatvec^t} - \ell_i^t} \leq \eps.
\]
We will use this bound to lower bound $\ell_i^t$ rather than taking the more standard approach of upper bounding $\dotp{\Wtilvec^{t}, \ellhatvec^t}$.
This perspective is also used in MWU for solving linear programs. We refer to the survey \cite{arora_mwu} for a comprehensive discussion.

If $\ell_i^t$ satisfies the distance penalty property from \cref{eq:distance-penalty}, then, plugging this penalty into the regret bound, we get the inequality:
\[
\frac{1}{T} \sum_{t=1}^T \p{\dotp{\Wtilvec^{t}, \ellhatvec^t} - \TV{h_i}{p} + \TV{h_i}{\rho^t}}
\leq \eps.
\]
Rearranging, this is equivalent to:
\[
\sigma_i
= \frac{1}{T} \sum_{t=1}^T \TV{h_i}{\rho^t}
\leq \TV{h_i}{p} + \eps - \frac{1}{T} \sum_{t=1}^T \dotp{\Wtilvec^{t}, \ellhatvec^t}.
\]
This motivates the second property of the loss function, the \textbf{weighted-sum} property.
We define this property as, for all $t \in [T]$:
\begin{equation}\label{eq:weighted-sum}
    \dotp{\Wtilvec^{t}, \ellhatvec^t} \geq -\eps.
\end{equation}
When both the distance-penalty property and the weighted-sum property are satisfied, the preceding calculations imply that
\[
\sigma_i \leq \TV{h_i}{p} + 2\eps.
\]
This is precisely the underestimation we wish to achieve according to \cref{eq:score-underestimation}. 
In the remainder of this section, we will pick specific choices for $\hat{\ell}_i^t$ and $\rho^t$ that allow us to satisfy these two properties, as described in \cref{eq:distance-penalty,eq:weighted-sum}.

\subsection{Distance-Penalty via Scheff\'e Functions}

We must choose $\hat{\ell}_i^t$ which can be computed from samples and whose expectation satisfies the distance-penalty property of \cref{eq:distance-penalty}. 
This property involves the terms $\TV{h_i}{\rho^t}$, which we cannot generally calculate efficiently, and $\TV{h_i}{p}$, which we cannot generally estimate accurately. 
Instead, we use Scheff\'e functions (\cref{def:scheffe}) to get unbiased estimators for the former and an in-expectation lower bound for the latter.

Let $S_i^t$ be the Scheff\'e function between $h_i$ and $\rho^t$.
Consider samples drawn as:
\begin{equation}
    X^t \sim \nu^t,
    \quad Y^t \sim p, 
    \quad Z^t_i \sim h_i ~ (\forall i \in [n]).
\end{equation}
Let $r^t(X^t) = \frac{\rho^t(X^t)}{\nu^t(X^t)}$ be the density ratio for importance sampling reweighting.

Applying \cref{lem:scheffe-unbiased}  with $f = \psi = h_i$, $g = \rho^t$ and $\omega = \nu^t$ leads to:
\[
\Ex{S_i^t(Z_i^t) - r^t(X^t) S_i^t(X^t) + \frac{1}{2}\p{r^t(X^t) - 1}} = \TV{h_i}{\rho^t}.
\]
Similarly, by \cref{lem:scheffe-lowerbound} with $f = h_i$, $g = \rho^t$ and $p$:
\[
\Ex{S_i^t(Z_i^t) - S_i^t(Y^t)} \leq \TV{h_i}{p}.
\]

This motivates choosing the empirical loss function to be the difference of the two statistics above:
\begin{equation}\label{eq:empirical-loss}
    \hat{\ell}_i^t = - S_i^t(Y^t) + r^t(X^t) S_i^t(X^t) + \frac{1-r^t(X^t)}{2}.
\end{equation}
Note that the terms depending on $Z_i^t$ have canceled out in $\hat\ell_i^t$. These terms, and $Z_i^t$ itself, are not needed and never used in the final algorithm.

By the preceding analysis, this choice of empirical loss function satisfies the distance-penalty property from \cref{eq:distance-penalty}:
\[
\ell_i^t = \Ex{\hat{\ell}_i^t} \leq \TV{h_i}{p} - \TV{h_i}{\rho^t}.
\]

\subsection{Weighted-Sum via Median Proxy}

Given this choice of empirical loss $\hat{\ell}_i^t$, we now turn our attention to finding $\rho^t$ that satisfies the weighted-sum property of \cref{eq:weighted-sum}.
Let $\Svec^t(x) = \p{S_1^t(x), \ldots, S_n^t(x)}$ be the vector of evaluations of the Scheff\'e functions at a given point $x$.
We must show that the following quantity is at least $-\eps$:
\begin{equation}\label{eq:w-l-dot-product}
\dotp{\Wtilvec^t, \ellhatvec^t}
= -\dotp{\Wtilvec^t, \Svec^t(Y^t)} + r^t\dotp{\Wtilvec^t, \Svec^t(X^t)} + \frac{1 - r^t(X^t)}{2}.
\end{equation}

Our strategy is to choose a proxy density $\rho^t$ where the Scheff\'e functions satisfy, for all $x \in \XX$,
\begin{equation}\label{eq:constant-scheffe-sum}
    \dotp{\Wtilvec^t, \Svec^t(x)} = \frac{1}{2}.
\end{equation}
Then, regardless of the sampled point $X^t$ and normalized weights $\Wtilvec^t$, this dot product will be a constant function.
Plugging this into \cref{eq:w-l-dot-product} implies that
\begin{equation} \label{eq:zero-weighted-loss}
    \dotp{\Wtilvec^t, \ellhatvec^t} = 0,
\end{equation}
satisfying the weighted-sum property.
It remains to show that such a choice of $\rho^t$ exists that leads to \cref{eq:constant-scheffe-sum}.

\begin{figure}[t]
    \centering
    \includegraphics[width=\linewidth]{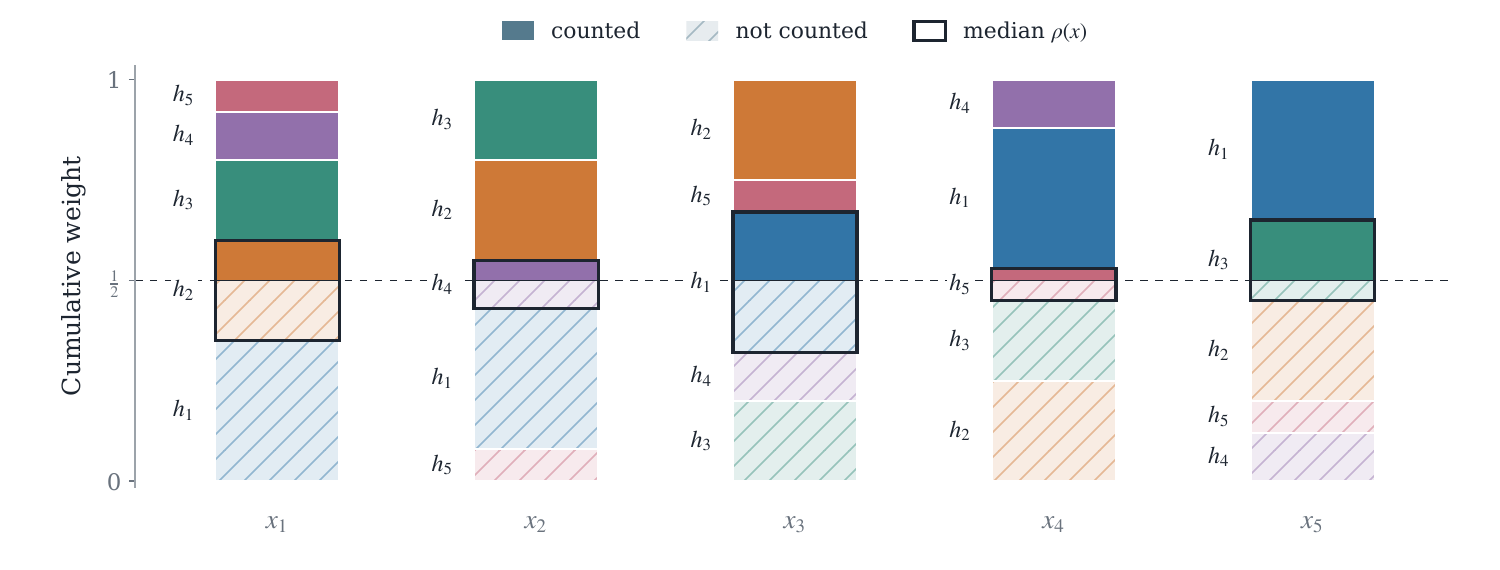}
    \caption{Depiction of the choice of weighted median. At each point $x$, the hypotheses (each given their own color) are sorted depending on the value of $h_i(x)$ with the width of the bars corresponding to weight $\Wtil_i^t$. The weighted median $\rho^t$ takes on the value of the bolded hypothesis pointwise in order to balance the sum of weights above $\rho^t$, $\dotp{\Wtilvec^t, \Svec^t}$, to be equal to $1/2$.}
    \label{fig:weighted-median}
\end{figure}

Unpacking the definition of Scheff\'e functions (\cref{def:scheffe}),
\begin{equation}\label{eq:scheffe-sum-unpack}
\dotp{\Wtilvec^t, \Svec^t(x)}
= \sum_{i=1}^n \Wtil_i^t \cdot
\begin{cases}
    1 &\qquad \text{ if } h_i(x) > \rho^t(x) \\
    0 &\qquad \text{ if } h_i(x) < \rho^t(x) \\
    S_i^t(x) &\qquad \text{ if } h_i(x) = \rho^t(x)
\end{cases},
\end{equation}
where in the equality case, we have the freedom to set $S_i^t(x)$ to any value in $[0,1]$.
This motivates the following choice of the proxy as a  \textbf{weighted median}. See \cref{fig:weighted-median} for a visual depiction.

\begin{definition}[Weighted Quantile]\label{def:quantile}
Given $\lambda \in [0,1]$, the \emph{weighted $\lambda$-quantile} of the hypotheses is a function $\rho^t$ defined pointwise for all $x \in \XX$ as
\[
\rho^t(x) = \min\left\{z \in \{h_1(x), \ldots, h_n(x)\}: \sum_{i: h_i(x) \leq z}\Wtil_i^t \geq \lambda \right\}.
\]
In words, $\rho^t(x)$ is set to be equal to the smallest density of any of the hypotheses at $x$ such that at most $1-\lambda$ of weight $\Wtilvec^t$ belongs to hypotheses with larger density.
\end{definition}

We will use the weighted median which is the weighted $1/2$-quantile.
By definition, at any $x$,
\[
w_0 = \sum_{i=1}^n \Wtil_i^t \cdot \mathbf{1}\{h_i(x) > \rho^t(x)\} \le \frac12.
\]
Furthermore,
\[
\sum_{i=1}^n \Wtil_i^t \cdot \mathbf{1}\{h_i(x) < \rho^t(x)\} < \frac12,
\]
as otherwise, a smaller value of $\rho^t(x)$ could be chosen.
In particular, it must be the case that
\[
w_1 = \sum_{i=1}^n \Wtil_i^t \cdot \mathbf{1}\{h_i(x) = \rho^t(x)\} > 0.
\]
Defining $S_i^t(x) = \frac{1/2-w_0}{w_1}$ for all $i$ and $x$ such that $h_i(x) = \rho^t(x)$, we have that \cref{eq:scheffe-sum-unpack} is exactly equal to $1/2$, and $\rho^t$ and $\hat\ell_i^t$ satisfy the weighted-sum property.

We have now found an empirical loss function and proxy that will allow us to satisfy the distance-penalty and weighted-sum loss desiderata. Recall that these properties and the construction of the losses depended on two assumptions about the proxy: 
(a) that we can evaluate its density; and (b) 
that we can estimate integrals about $\rho^t$ using importance sampling with a reference distribution $\nu^t$.
We now show that, as defined, $\rho^t$ satisfies these two assumptions.

\paragraph{Weighted Quantile Evaluation}
Evaluation of the weighted $\lambda$-quantile involves finding the weighted quantile of a list of numbers $h_1(x), \ldots, h_n(x)$, each of which requires an $O(1)$ time density query to obtain.
This can be done in $O(n)$ time by the standard median-of-medians algorithm. See \cref{lem:find-weighted-quantile} for details.

\paragraph{Reference Distribution}
The weighted median is sampleable via importance sampling with respect to the mixture defined as the weighted average of the hypotheses.
Specifically, given any non-negative values $\{\Wtil_i\}_{i=1}^n$ summing to one, we can define a mixture distribution over the hypotheses as $\hmix = \sum_{i=1}^n \Wtil_i h_i$. While a mixture depends on the weights $\Wtil_i$, this will always be clear from context so we drop the dependence on them for simplicity.
In round $t$, let $\hmix^t=\sum_i \Wtil_i^{t}h_i$ be the mixture. Then, by the following lemma, we have that $\rho^t$ and $\hmix^t$ satisfy $\rho^t(x) \leq 2 \hmix^t(x)$ for all $x$.
\begin{lemma}\label{lem:property-weighted-median}
For fixed normalized weights $\Wtilvec$, let $\rho$ be the corresponding weighted $\lambda$-quantile and let $\hmix$ be the mixture distribution.
Then, 
\[
    \rho \leq \p{\frac{1}{1-\lambda}} \hmix.
\]
\end{lemma}
\begin{proof}[Proof of \cref{lem:property-weighted-median}]
The total weight of hypotheses that are above the weighted $\lambda$-quantile is at most $1-\lambda$ by definition.
Therefore, at any $x \in \XX$,
\[
\hmix(x)=\sum_{j=1}^n \Wtil_j h_j(x)
\geq \sum_{j:h_j(x)\geq \rho(x)}\Wtil_j h_j(x)
\geq \rho(x) (1-\lambda). \qedhere
\]
\end{proof}


\subsection{Estimating Scores}

We now have a choice of loss function $\hat{\ell}_i^t$ and proxy $\rho^t$ that will yield scores $\sigma_i = \frac{1}T \sum_{t=1}^T \TV{h_i}{\rho^t}$ which are valid and will yield optimal guarantees for the proper and mixtures setting.
It still remains to actually estimate these scores.
Given the definition of valid scores, it suffices to estimate the scores by $\sigmahat_i$ within $\pm \eps$.

A natural choice of scores would be to use the relationship between expectation of Scheff\'e functions and TV distance from \cref{lem:scheffe-tv} which we used to design $\hat{\ell}_i^t$.
Na\"ively, this would require us to draw samples $Z_i^t \sim h_i$ every round and evaluate $\rho^t$ at each of these samples in order to determine the value of the corresponding Scheff\'e function.
(These terms canceled when designing $\hat{\ell}_i^t$.) 
To avoid this, we will instead consider the alternative version of TV distance given in \cref{def:tv} which we restate here:
\[
\TV{f}{g}
= \frac{1}{2}\p{\|f\|_1 + \|g\|_1} - \|\min(f,g)\|_1.
\]

Recall that $X^t \sim \hmix^t$.
We will estimate the scores by:
\[
\sigmahat_i^t=\frac{1+r^t(X^t)}{2}-\frac{\min\{h_i(X^t),\rho^t(X^t)\}}{\hmix^t(X^t)},
\quad \text{ and } \quad
\sigmahat_i =\frac{1}{T} \sum_{t=1}^T \sigmahat_i^t.
\]

The following expression shows that $\sigmahat_i^t$ estimates $\TV{h_i}{\rho^t}$.
\begin{align*}
    \sigma_i^t
    &=\mathbb{E}_{X^t \sim \hmix^t}[\sigmahat_i^t]\\
    &=\int\left(\frac{1+r^t}{2}-\frac{\min\{h_i,\rho^t\}}{\hmix^t}\right) \hmix^t d\mu\\
    &=\int\left(\frac{h_i+\rho^t}{2}-\min\{h_i,\rho^t\}\right) d\mu\\
    &=\frac{1+\norm{\rho^t}_1}{2}-\int\min\{h_i,\rho^t\} d\mu\\
    &=\TV{h_i}{\rho^t}.
\end{align*}
The third equality follows from the fact that $h_i$ and $\hmix$ are distributions, so $\int\frac{\hmix^t}{2}d\mu=\int\frac{h_i}{2}d\mu=\frac{1}{2}$.
We will use $\sigmahat_i^t$ as the auxiliary statistics in the MWU theorem, \cref{thm:mwu-stochastic}.

\subsection{Putting the pieces together}
In this section we prove our main proper guarantee in \cref{thm:proper}. Note that while \cref{alg:proper} only outputs scores, we can easily convert this into a proper output via \cref{lem:proper-from-scores}.

\begin{algorithm}[ht!]
\caption{Proper Hypothesis Selection via MWU}
\label{alg:proper}
\begin{algorithmic}[1]
\Require Sample access to $p$. Sample/query access to $h_1, \ldots, h_n$. Accuracy $\eps$. Failure probability $\delta$.
\Ensure Estimated scores $\sigmahat_1, \ldots, \sigmahat_n$.

\State $T \gets \Theta\p{\frac{\log(n/\delta)}{\eps^2}}$ and $\eta \gets \Theta\p{\sqrt{\frac{\log n}{T}}}$.
\State $W_i^1 \gets 1, \sigmahat_i\gets 0$ for all $i \in [n]$.
\For{$t = 1, \ldots, T$}
    \State Set $\Wtilvec^{t}$ to be normalization of $\mathbf{W}^{t}$.
    \State Use $\Wtilvec^{t}$ to define $\hmix^t$ and $\rho^t$.
    \State Draw $X^t\sim \hmix^t$ and $Y^t\sim p$.
    \State Query $h_i(X^t),h_i(Y^t)$ for all $i\in[n]$, compute $\hmix^t(X^t)$.
    \State Compute the two weighted medians $\rho^t(X^t),\rho^t(Y^t)$.
    \For{$i=1,\ldots, n$}
        \State Compute Scheff\'e functions $S_i^t(X^t),S_i^t(Y^t)$.
        \State Compute loss $\hat{\ell}_i^t$ and score $\sigmahat_i^t$.
        \State $\sigmahat_i \gets \sigmahat_i+\sigmahat_i^t/T$.
        \State $W^{t+1}_i\gets W^{t}_i\exp(-\eta \hat{\ell}_i^t)$.
    \EndFor
\EndFor

\State \Return $\sigmahat_1, \ldots, \sigmahat_n$
\end{algorithmic}
\end{algorithm}

\proper*

\begin{proof}[Proof of \cref{thm:proper}]

\item[] \paragraph{Bounded ranges.}
\cref{lem:property-weighted-median} implies $r^t\in [0,2]$. Since $S_i^t\in [0,1]$, we have that
\[
    \hat{\ell}_i^t=\frac12-S_i^t(Y^t)+r^t\left(S_i^t(X^t)-\frac12\right)\in [-\frac32,\frac32].
\]
Moreover, since $0\leq\frac{\min\{h_i(X^t), \rho^t(X^t)\}}{\hmix^t(X^t)}\leq r^t$, we have that $ \frac{1+r^t}{2}-r^t\leq \sigmahat_i^t\leq \frac{1+r^t}{2}$, which implies
\[
    \sigmahat_i^t\in\left[-\frac12,\frac32\right].
\]

\paragraph{Applying MWU.}
We can therefore apply \cref{thm:mwu-stochastic} with the losses $\hat\ell_i^t$ defined as in \cref{eq:empirical-loss}, the scores $\hat\sigma_i^t$ serving as the auxiliary statistics, $B_0 = 3$ and $B_1 = 2$. As a result, we have that, for a sufficiently large constant $c$ and $T = c \eps^{-2} \log(n / \delta)$, with probability at least $1-\delta$,
\begin{equation}
    \frac{1}{T} \sum_{t=1}^T \p{\dotp{\Wtilvec^{t}, \ellhatvec^t} - \ell_i^t} \leq \eps
\end{equation}
and
\begin{equation}
    \frac{1}{T} \abs{\sum_{t=1}^T \p{\hat{\sigma}_i^t - \sigma_i^t}} \leq \eps,
\end{equation}
simultaneously for all $i \in [n]$. 
Because the proxies and losses are chosen to satisfy the distance-penalty and zero-weighted-loss properties (\cref{eq:distance-penalty,eq:zero-weighted-loss}), the stochastic MWU guarantee on the losses implies
\begin{equation}
    - \eps \leq \frac{1}{T} \sum_{t 
    =1}^T \ell_i^t \leq  \TV{h_i}{p} - \frac{1}{T} \sum_{t=1}^T \TV{h_i}{\rho^t} = \TV{h_i}{p} - \frac{1}{T} \sum_{t=1}^T \sigma_i^t.
\end{equation}
Rearranging, the scores satisfy
\begin{equation}
 \sigma_i = \frac{1}{T} \sum_{t=1}^T \sigma_i^t \leq \TV{h_i}{p} + \eps.
\end{equation}

Combining with the stochastic MWU guarantee on the scores, we find that the empirical scores satisfy the underestimation property (\cref{eq:score-underestimation}):
\begin{equation}
    \sigmahat_i \leq \sigma_i + \eps \leq \TV{h_i}{p} + 2\eps.
\end{equation}
Further, the empirical scores satisfy the triangle property (\cref{eq:score-triangle-inequality}):
\begin{equation}
    \sigmahat_i + \sigmahat_j \geq \sigma_i + \sigma_j - 2 \eps \geq \TV{h_i}{h_j} - 2 \eps.
\end{equation}
Therefore, the empirical scores satisfy \cref{def:valid scores} and are valid. By \cref{lem:proper-from-scores}, there exists an $O(n)$-time algorithm that outputs $h_i$ such that
\begin{equation}
    \TV{h_i}{p} \leq 3 \OPT + 6\eps.
\end{equation}
Rescaling parameters by a constant factor gives the desired bound.

Each round of \cref{alg:proper} uses one sample from $p$ and runs in $O(n)$ time. Thus the algorithm uses $T=O(\eps^{-2}\log \p{n / \delta})$ samples and runs in $O(nT)=O(n\eps^{-2}\log \p{n / \delta})$ time. 
\end{proof}

%% file: 05-mixture.tex
We now show that our algorithm from \cref{sec:proper} also readily implies a corollary for outputting the \emph{optimal mixture} of the $h_i$.\footnote{Note that we have to clip the scores in this section to be non-negative but we omit this detail for simplicity. If some $\sigma_k = 0$ we can also let $\alpha_k = 1$.} 

\begin{lemma}[Scores to mixtures]\label{lem:scores_to_mixtures}
Given non-negative values $\sigma_1, \ldots, \sigma_n$ and $\eps > 0$ satisfying
    \begin{enumerate}
        \item $\sigma_i \le \TV{h_i}{p} + \eps \quad \forall i, $ and 
        \item  $\sigma_i + \sigma_j \ge \TV{h_i}{h_j} - \eps \quad \forall i \ne j$,
    \end{enumerate}
    with $O(n \log n)$ further post-processing, we can output a probability distribution $\alpha = (\alpha_1, \ldots, \alpha_n)$ over $[n]$ satisfying
    \begin{equation}\label{eq:mixture_guarantee}
    \sum_{i = 1}^n \alpha_i \cdot  \TV{p}{h_i} \le \left( 3 - \frac{2}n \right) \OPT + O(\eps).
\end{equation}
\end{lemma}

As stated in \cref{sec:intro}, the factor $3-2/n$ is optimal for outputting a mixture \cite{aamand26a}. This guarantee is most interesting for constant values of $n$, e.g. for $n = 2$, one can obtain a multiplicative factor of $2$ by outputting a mixture over $h_1$ and $h_2$, even though a proper output \emph{must incur} a factor of $3$, even for $n = 2$ \cite{BousquetKS19}. The proof of the lemma is simple and is already present in the work of \cite{aamand26a}, but we give more details for completeness.

\begin{proof}[Proof of \cref{lem:scores_to_mixtures}]
First, we recall the following technical result of \cite{aamand26a}:

\begin{claim}[{\cite[Section~4]{aamand26a}}]
\label{claim:mixture_weights}
Let $\sigma = (\sigma_1, \ldots, \sigma_n)$ be arbitrary positive values and define $\Sigma \in\mathbb{R}^{n\times n}$ by
\[
\Sigma_{ij}=
\begin{cases}
\sigma_i+\sigma_j, & i\ne j,\\
0,       & i=j.
\end{cases}
\]
Then the linear system $\Sigma \alpha \le  \left(2-\frac{2}{n}\right) \sigma$ is feasible where $\alpha = (\alpha_1, \ldots, \alpha_n)$ is restricted to be a valid probability distribution. Moreover, $\alpha$ can be computed from $\sigma$ in $O(n\log n)$ time (without forming $\Sigma$).
\end{claim}
Note the above claim does not use any additional properties of $\sigma$. By using the additional hypothesis of the lemma, we can show that the distribution $\alpha$ obtains the optimal mixture result. Indeed, letting $i^*$ be the index of the optimal hypothesis $\hstar$, we have 
\begin{align*}
\sum_j \alpha_j \cdot \TV{p}{h_j} &\le \OPT+\sum_{j\ne i^*}\alpha_j \cdot \TV{h_{i^*}}{h_j}\\
&\le \OPT+\sum_{j\ne i^*}\alpha_j \cdot (\sigma_{i^*}+\sigma_j) + O(\eps) \quad \text{(using \cref{eq:score-triangle-inequality})}\\
&\le \OPT+\left(2-\frac{2}{n}\right) \cdot \sigma_{i^*} + O(\eps) \quad \text{(using row $i^*$ of Claim \ref{claim:mixture_weights})}\\
&\le \left(3-\frac{2}{n}\right)\OPT+O(\eps) \quad \text{(using \cref{eq:score-underestimation})},
\end{align*}
as desired.
\end{proof}

%% file: 06-improper.tex

The improper algorithm is conceptually very similar to the algorithm in the proper case.
The main difference starts by noticing that if the proxy $\rho$ has mass far from $1$, we will pay a price as we need to output a normalized distribution $q$.
We will need to adjust the choice of loss function in order to account for the mass of $\rho$ which will have downstream effects on the choice of weighted quantile (we will not necessarily use the median) as well as the specific instantiation of MWU.

\subsection{Proper to Improper: Proxy Normalization}

In the proper setting, we constructed proxies $\rho^1,\ldots,\rho^T$ whose time-averaged distance scores satisfy
\[
    \sigma_i=\frac1T\sum_{t=1}^T\TV{h_i}{\rho^t}
    \leq \TV{h_i}{p}+\eps.
\]
These scores can be estimated efficiently, and selecting a hypothesis with the smallest estimated score gives the proper guarantee.
By convexity, the average proxy satisfies
\[
    \TV{h_i}{\rhobar}\leq\sigma_i,
    \qquad \rhobar=\frac1T\sum_{t=1}^T\rho^t.
\]
Thus, under generalized TV distance, $\rhobar$ is already a $2\OPT+\eps$ approximation: if $\hstar=h_{i^*}$ is a closest hypothesis to $p$, then
\[
    \TV{\rhobar}{p}
    \leq \TV{\rhobar}{\hstar}+\TV{\hstar}{p}
    \leq \sigma_{i^*}+\OPT
    \leq 2\OPT+\eps.
\]
Unfortunately, $\rhobar$ need not have mass close to $1$.
The following lemma describes the cost of rounding to a distribution.
\begin{lemma}\label{lemma:rounding}
Let $m(\rho)=\int \rho d\mu$. There exists a probability distribution $q$ such that 
\[
\TV{\rho}{q}\leq \frac{|m(\rho)-1|}{2}.
\]
\end{lemma}
\begin{proof}[Proof of \cref{lemma:rounding}]
Simply define $q=\rho/m(\rho)$. Then 
\[
    \TV{\rho}{q}
    =\frac12\int \left|\rho-q\right| d\mu
    =\frac12\int \left|1-\frac{1}{m(\rho)}\right|\rho d\mu
    =\frac{\left|m(\rho)-1\right|}{2}.
\]
If $\rho$ has mass $0$, we can take $q$ to be any distribution, e.g., $h_1$.
\end{proof}
In particular, the triangle inequality implies that $q$ has distance $2\OPT+\frac{\left|m(\rho)-1\right|}{2}+\eps$ to $p$ if $\rho$ is the proxy from the proper setting.
This approximation can be bad, as we have no requirement that $\rho$ has mass $1 \pm \eps$ in the proper setting.
To fix this worse approximation, we require stronger guarantees on the scores $\sigma_i$, so that they also cover the cost of rounding $\rho$ to a probability distribution. We replace the initial requirement of the scores that $\sigma_i\leq \TV{p}{h_i}+\eps$ by the following constraint that covers the cost of rounding:
\begin{align}\label{eq:new-score-guarantee}
    \sigma_i\leq \TV{p}{h_i}-\frac{|m(\rho)-1|}{2}+\eps.
\end{align}
If we can find $\rho$ and scores satisfying these requirements, then $q$ from~\cref{lemma:rounding} will be the desired output. Indeed, applying the triangle inequality through the closest hypothesis $\hstar$ gives
\[
\TV{p}{\rho}\leq \TV{p}{\hstar}+\TV{\hstar}{\rho}\leq 2\OPT-\frac{|m(\rho)-1|}{2}+\eps.
\]
Rounding $\rho$ to $q$ and applying triangle inequality with~\cref{lemma:rounding} gives the desired approximation guarantee of $q$. We note that~\cref{eq:new-score-guarantee} can be written as two constraints, namely defining
\begin{equation}
    \label{eq:A-B-definitions}
    A_i(\rho):=\sigma_i-\TV{p}{h_i}-\frac{m(\rho)-1}{2}, \quad \text{and}\quad B_i(\rho):=\sigma_i-\TV{p}{h_i}+\frac{m(\rho)-1}{2}\,,
\end{equation}
the constraints are 
\begin{align}\label{eq:improper-constraints}
A_i(\rho)\leq \eps \quad \text{and}\quad B_i(\rho)\leq \eps.
\end{align}
Note that
\[
B_i(\rho) = A_i(\rho) + m(\rho)-1.
\]

Furthermore,
\[
\sigma_i-\frac{m(\rho)-1}{2}=\frac{1}{2} \int |\rho-h_i| d\mu -\frac{m(\rho)-1}{2}=\int(h_i-\rho)_+\,d\mu,
\]
and similarly
\[
    \sigma_i+\frac{m(\rho)-1}{2}
    =\frac12\int|\rho-h_i|\,d\mu+\frac{m(\rho)-1}{2}
    =\int(\rho-h_i)_+\,d\mu,
\]
so we can write 
\begin{align}\label{eq:alternative-A-B-definitions}
    A_i(\rho)=\int(h_i-\rho)_+d\mu-\TV{p}{h_i},
    \quad\text{and}\quad
    B_i(\rho)=\int(\rho-h_i)_+d\mu-\TV{p}{h_i}.
\end{align}
With this expression, we see that the constraint $A_i(\rho)\leq \eps$ discourages giving $\rho$ too little mass, and the constraint $B_i(\rho)\leq \eps$ discourages giving $\rho$ too much mass.
Compared to the proper setting where simply $\sigma_i=\TV{\rho}{h_i}\leq \TV{p}{h_i}+\eps$, our new constraints require a better upper bound on $\sigma_i$ when the mass of $\rho$ is far from one.

\paragraph{Loss Desiderata}
As in the proper setting, our goal will be to run multiplicative weights to satisfy the constraints of~\cref{eq:improper-constraints} simultaneously. 
Again, we have to define sample based losses $\hat \ell_{i,A}^t$ and $\hat \ell_{i,B}^t$ and their expectations $\ell_{i,A}^t=\E[\hat \ell_{i,A}^t]$ and  $\ell_{i,B}^t=\E[\hat \ell_{i,B}^t]$ such that for every $i$,
\[
\ell_{i,A}^t\leq -A_i(\rho)\quad \text{and} \quad \ell_{i,B}^t\leq -B_i(\rho).
\]
Denote by $\Wtil_{i,A}^t$ and $\Wtil_{i,B}^t$ the normalized weights for the multiplicative weights update algorithm corresponding to the constraints in~\cref{eq:improper-constraints}, so $\sum_i(\Wtil_{i,A}^t+\Wtil_{i,B}^t)=1$. Moreover, denote $\Wtilvec^t$ the vector of   the $\Wtil_{i,A}^t$ and $\Wtil_{i,B}^t$ and $\ellhatvec^t$, the vector of the $\hat\ell_{i,A}^t$ and $\hat\ell_{i,B}^t$. We need to ensure that $\rho$ is chosen such that 
\begin{align}\label{eq:improper-rho-requirement}
\langle \Wtilvec^t,\ellhatvec^t\rangle \geq R-\eps,
\end{align}
where $R$ is the regret contribution of the MWU guarantee.
With the number of MWU rounds $T$ chosen sufficiently large (so $R$ is small), the MWU guarantee then ensures that
\[
\min_{\substack{i\in[n]\\ C\in\{A,B\}}}
\frac1T\sum_{t=1}^T\ell_{i,C}^t\geq -O(\eps).
\]
Finally, by convexity of $\int(h_i-\rho)_+$ and $\int(\rho-h_i)_+$, choosing $\rho=\frac 1T \sum_{t=1}^T\rho^t$, gives that with this $\rho$, the constraints in~\cref{eq:improper-constraints} are satisfied. 
In the improper setting, we will need a more powerful multiplicative weights guarantee to account for the fact that losses can have large magnitude as we will see below, but the general strategy remains the same as in the proper setting with these new constraints.

\paragraph{Choosing the Loss}
For readability, we suppress $t$ in the following.
Let us assume $\rho$ is given and focus on how we define the losses. The strategy is quite similar to the proper setting. Namely, we cannot directly estimate $\TV{p}{h_i}$, but we can essentially estimate a lower bound of it by looking at how $p$ behaves on the Scheff\'e function between $\rho$ and $h_i$. Again define $S_i(x)$ to be $1$ when $h_i(x)>\rho(x)$ and $0$ when $h_i(x)<\rho(x)$. We will define the value of $S_i(x)\in [0,1]$ later when $h_i(x)=\rho(x)$.
Moreover, define $\Wtil_i=\Wtil_{i,A}+\Wtil_{i,B}$ and again let $\hmix=\sum_i \Wtil_i h_i$. Given samples $Y\sim p$ and $X\sim \hmix$, we define
the importance-sampling ratio
\[
    r(X)=\frac{\rho(X)}{\hmix(X)}
\]
and the loss estimators
\[
    \hat\ell_{i,A}=r(X)S_i(X)-S_i(Y),
\]
and
\[
\hat\ell_{i,B}
= 1-S_i(Y)-r(X)\bigl(1-S_i(X)\bigr)
= \hat\ell_{i,A} + (1-r(X))
\]
Recall that $\ell_{i,A}=\E[\hat \ell_{i,A}]$ and $\ell_{i,B}=\E[\hat \ell_{i,B}]$. The following lemma bounds the expected values of these losses.

\begin{lemma}\label{lem:improper-loss-expectations}
For every $i\in[n]$,
\[
    \ell_{i,A}\leq -A_i(\rho)
    \qquad\text{and}\qquad
    \ell_{i,B}\leq -B_i(\rho).
\]
\end{lemma}

\begin{proof}[Proof of \cref{lem:improper-loss-expectations}]
\begin{align*}
    \ell_{i,A}
    &=\int(\rho-p)S_i\,d\mu\\
    &=\int(h_i-p)S_i\,d\mu
      -\int(h_i-\rho)S_i\,d\mu\\
    &\leq \TV{p}{h_i}-\int(h_i-\rho)_+\,d\mu\\
    &=-A_i(\rho),
\end{align*}
where the inequality uses $0\leq S_i\leq 1$, and the last
equality follows from~\cref{eq:alternative-A-B-definitions}.
The bound for $\ell_{i,B}$ follows similarly.
\end{proof}

\paragraph{Choosing the Proxy} 
Having defined the losses to have the desired expectations, we turn to defining $\rho$. Again, our goal is to pick $\rho$ so that~\cref{eq:improper-rho-requirement} holds. 
Let $a=\sum_i\Wtil_{i,A}$ and $b=\sum_i\Wtil_{i,B}$ with $a + b = 1$.

\begin{equation*}
    \begin{split}
        \dotp{\Wtilvec,\ellhatvec}
    &=\sum_i\bigl(
        \Wtil_{i,A}\hat\ell_{i,A}
        +\Wtil_{i,B}\hat\ell_{i,B}
      \bigr)\\
    &=\sum_i\p{
        \p{\Wtil_{i,A} + \Wtil_{i,B}}\hat\ell_{i,A}
        +\Wtil_{i,B}(1-r(X))
      }\\
    &=r(X)\dotp{\Wtilvec, \Svec(X)}
      -\dotp{\Wtilvec, \Svec(Y)}
      +(1-r(X))b.
    \end{split}
\end{equation*}

\begin{figure}[ht]
    \centering
    \includegraphics[width=\linewidth]{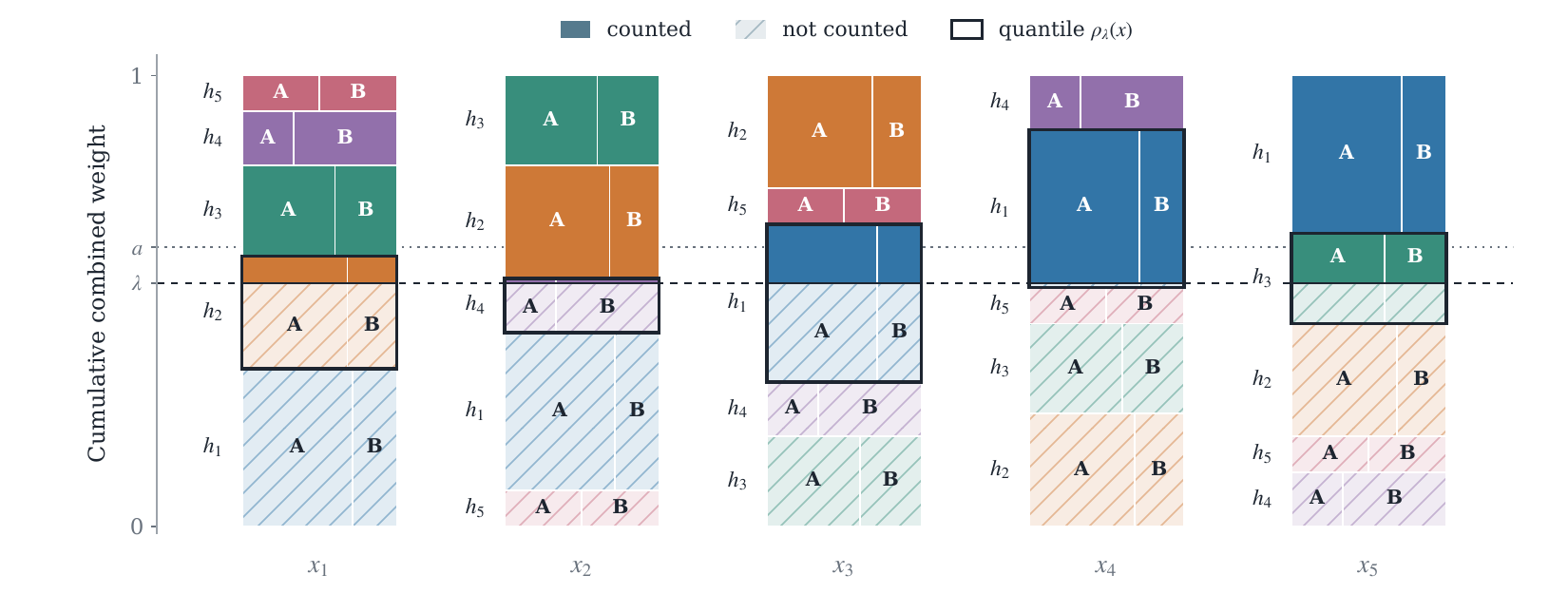}
    \caption{Depiction of the choice of weighted $\lambda$-quantile. At each point $x$, the hypotheses are sorted depending on the value of $h_i(x)$ with the area of the bars corresponding to weight $\Wtil_i$ split into $A$ and $B$ terms. The weighted $a$-quantile $\rho^t$ takes on the value of the bolded hypothesis pointwise in order to balance the sum of weights above $\rho^t$, $\dotp{\Wtilvec, \Svec}$, to be equal to the sum of $\Wtil_{i,B}$ weights. We will choose $\lambda$ to be slightly smaller than $a$ in order to balance with the second-order MWU regret bound.}
    \label{fig:weighted-quantile}
\end{figure}

Analogous to the proper setting, we could choose $\rho$ such that $\dotp{\Wtilvec, \Svec(x)} = b$ for all $x \in\XX$ by choosing the weighted $\lambda$-quantile for $\lambda=1-b=a$ (see \cref{def:quantile}).
Rather than choosing the weighted median, this will cancel out the $(1-r(X))b$ term in the final equation above.
See \cref{fig:weighted-quantile} for a visual depiction.

Choosing $\lambda = a$ comes with a new problem compared to the proper setting.
If $a \approx 1$, then the range of the statistic, given by $r(X)$, may be unbounded.
Even if $r(X)$ is finite, the regret $R$ of the MWU used for the proper case will scale with $r(X)^2$.
For these reasons, we will consider $\lambda = a-c\eps$ for some constant $c$; this incurs a penalty which is within our additive $\eps$ tolerance.
Continuing from the calculations above,
\begin{equation}\label{eq:weighted-loss}
    \begin{split}
        \dotp{\Wtilvec,\ellhatvec}
&=r(X)(1-\lambda)-(1-\lambda) +(1-r(X))b\\
&=\left(a-\lambda\right)(r(X)-1) \\
&= c\eps (r(X)-1).
    \end{split}
\end{equation}
We will use this to balance this against the regret guarantee of a more sophisticated MWU guarantee which takes the second-moment of the empirical losses into account in order to satisfy \cref{eq:improper-rho-requirement}.

\subsection{Building the Proxy via Second-Order MWU}
We now state the version of MWU that we will employ and defer the proof to \cref{sec:missing-proofs}.

\begin{theorem}[Second-order stochastic MWU]
\label{thm:mwu-second-order}
Fix integers $N\geq 2$ and $T\geq 1$, a learning rate $\eta>0$,
and a failure probability $\delta\in(0,1)$.
In each round $t$, let $\hat\ell_i^t$, $i\in[N]$, be sampled
losses with conditional means
\[
    \ell_i^t=\Ex[t]{\hat\ell_i^t}.
\]
The losses may depend arbitrarily on the history before round $t$
and may be arbitrarily correlated within a round.
Assume that, almost surely,
\[
    |\eta\hat\ell_i^t|\leq \frac14
    \qquad\text{for all }i\in[N],\ t\in[T].
\]

Initialize $W_i^1=1$ for every $i\in[N]$. In each round $t$,
define the normalized weights
\[
    \Wtil_i^t=\frac{W_i^t}{\sum_{j=1}^N W_j^t}
\]
and, after observing the sampled losses, update
\[
    W_i^{t+1}
    =W_i^t\exp\left(
        -\eta\hat\ell_i^t+\eta^2(\hat\ell_i^t)^2
    \right).
\]
Then, with probability at least $1-\delta$, simultaneously
for every $i\in[N]$,
\[
    \frac1T\sum_{t=1}^T
    \left(
        \dotp{\Wtilvec^t,\ellhatvec^t}-\ell_i^t
    \right)
    \leq
    \frac{\log N+\log(N/\delta)}{\eta T}
    +\frac{3\eta}{T}\sum_{t=1}^T
        \sum_{j=1}^N\Wtil_j^t(\hat\ell_j^t)^2.
\]
\end{theorem}
Essentially, this theorem is saying that if we are slightly more clever about the multiplicative weight updates, we can bound the regret of our algorithm in terms of the weighted squared losses of the experts. This is similar in spirit to Bernstein's inequality, which uses variance information
to improve on bounds based only on the range. Here, the weighted second moment of the losses plays an analogous role.
Note that the theorem compares the weighted loss of the algorithm to the \emph{expected} loss of a fixed expert in hindsight. We could also compare to the empirical losses $\hat \ell_i^t$ instead of the expected losses $\ell_i^t$. In that case we would have a similar bound except without the $\log(N/\delta)/(\eta T)$ which comes from proving concentration of the average of the $(\ell_i^t)_{t\in [T]}$ around their mean.

Our next goal is to apply~\cref{thm:mwu-second-order} with the losses defined above with respect to a $\rho^t$ which is roughly a weighted $a^t=\sum_i\Wtil_{i,A}^t$ quantile of $h_1,\dots, h_n$. We want to show that after $T=O(\frac{\log (n/\delta)}{\eps^2})$ rounds, the MWU guarantee gives that on average (over $t\in [T]$) the constraints of~\cref{eq:improper-constraints} are satisfied. Convexity then gives that the average of the $\rho^t$ defined along the way satisfy all the constraints.

\begin{theorem}\label{thm:improper-proxy}
Let $0<\eps\leq 1/64$ and $\delta\in(0,1)$.
Apply the MWU algorithm of~\cref{thm:mwu-second-order}
to the losses defined above with learning rate $\eta=\eps$,
choosing $\rho^t$ to be the weighted $\lambda^t$-quantile
with weights $\Wtil_i^t$, where $ \lambda^t=\max\{0,a^t-8\eps\}$.
After $T=O(\eps^{-2}\log(2n/\delta))$ rounds, with probability
at least $1-\delta$, the average proxy
$\rhobar=\frac1T\sum_{t=1}^T\rho^t$ satisfies
\[
    A_i(\rhobar)\leq O(\eps)
    \qquad\text{and}\qquad
    B_i(\rhobar)\leq O(\eps)
    \qquad\text{for every }i\in[n].
\]
\end{theorem}

\begin{proof}[Proof of \cref{thm:improper-proxy}]
We apply~\cref{thm:mwu-second-order}
to the $2n$ coordinates indexed by $(i,C)$, where
$i\in[n]$ and $C\in\{A,B\}$, with
\[
    \eta=\eps,
    \qquad
    T=\left\lceil\frac{\log(2n/\delta)}{\eps^2}\right\rceil,
    \qquad
    \lambda^t=\max\{0,a^t-8\eps\}.
\]

We first bound the weighted squared losses in a single round,
suppressing $t$ as before. Write
\[
    V=\sum_i\left(
        \Wtil_{i,A}\hat\ell_{i,A}^2
        +\Wtil_{i,B}\hat\ell_{i,B}^2
    \right).
\]
Expanding $V$ using the definitions of the losses gives
\begin{align*}
    V
    &=\sum_i\Wtil_{i,A}\bigl(r(X)S_i(X)-S_i(Y)\bigr)^2+\sum_i\Wtil_{i,B}
        \bigl(1-S_i(Y)-r(X)(1-S_i(X))\bigr)^2\\
    &\leq r(X)^2\sum_i\left(
        \Wtil_{i,A}S_i(X)+\Wtil_{i,B}(1-S_i(X))
    \right)+\sum_i\left(
        \Wtil_{i,A}S_i(Y)+\Wtil_{i,B}(1-S_i(Y))
    \right),
\end{align*}
where we dropped the nonpositive cross terms and used
$S_i^2\leq S_i$ and $(1-S_i)^2\leq 1-S_i$.

The two sums involve the same expression evaluated at $X$ and $Y$.
To bound them, define
\[
    c(x):=\sum_i\left(
        \Wtil_{i,A}S_i(x)
        +\Wtil_{i,B}(1-S_i(x))
    \right).
\]
Using that $\Wtil_{i,A}=\Wtil_i-\Wtil_{i,B}$ gives
\begin{align*}
    c(x)
    &=\sum_i\Wtil_i S_i(x)
      +\sum_i\Wtil_{i,B}
      -2\sum_i\Wtil_{i,B}S_i(x)\\
    &=(1-\lambda)+(1-a)-2\sum_i\Wtil_{i,B}S_i(x)\\
    &\leq 2(1-\lambda),
\end{align*}
where we used $\sum_i\Wtil_i S_i(x)=1-\lambda$,
$\sum_i\Wtil_{i,B}=1-a$, and $\lambda\leq a$.
Substituting this bound into the preceding estimate yields
\[
    V\leq r(X)^2c(X)+c(Y)
    \leq 2(1-\lambda)(r(X)^2+1)
    \leq 2r(X)+2.
\]
The last inequality uses the quantile bound
$(1-\lambda)\rho\leq\hmix$, which implies $(1-\lambda)r(X)\leq 1$.

Moreover, $\lambda\leq 1-8\eps$, so
\[
    |\hat\ell_{i,A}|,\ |\hat\ell_{i,B}|
    \leq \max\{1,r(X)\}
    \leq \frac{1}{1-\lambda}
    \leq \frac{1}{8\eps}.
\]
Thus the step-size condition of~\cref{thm:mwu-second-order}
is satisfied.

Our goal is to lower bound
$\frac1T\sum_{t=1}^T\ell_{i,C}^t$
for every $i\in[n]$ and $C\in\{A,B\}$.
Applying~\cref{thm:mwu-second-order} with $\eta=\eps$,
we obtain, with probability at least $1-\delta$,
simultaneously for all these coordinates,
\begin{align*}
    \frac1T\sum_{t=1}^T\ell_{i,C}^t
    &\geq
    \frac1T\sum_{t=1}^T
    \left(
        \dotp{\Wtilvec^t,\ellhatvec^t}-3\eps V^t
    \right)
    -\frac{\log(2n)+\log(2n/\delta)}{\eps T}\\
    &\geq
    \frac1T\sum_{t=1}^T
    \left(
        \dotp{\Wtilvec^t,\ellhatvec^t}-3\eps V^t
    \right)
    -2\eps,
\end{align*}
where the last inequality follows from our choice of $T$.
Thus, it suffices to lower bound
$\dotp{\Wtilvec^t,\ellhatvec^t}-3\eps V^t$
in each round.

Suppressing $t$ again, recall that
\[
    \dotp{\Wtilvec,\ellhatvec}=(a-\lambda)(r(X)-1),
    \qquad
    0\leq a-\lambda\leq 8\eps,
    \qquad
    V\leq 2r(X)+2.
\]
If $r(X)\leq 1$, we immediately get that 
\[
\dotp{\Wtilvec,\ellhatvec}-3\eps V\geq (a-\lambda)(r(X)-1)-12\eps\geq -20\eps
\]
On the other hand, if $r(X)>1$, the quantile bound $(1-\lambda)r(X)\leq 1$ implies
$\lambda>0$, so $a-\lambda=8\eps$. Hence
\[
    \dotp{\Wtilvec,\ellhatvec}-3\eps V
    \geq 8\eps(r(X)-1)-3\eps(2r(X)+2)
    =2\eps r(X)-14\eps
    \geq -14\eps.
\]

In either case, $\dotp{\Wtilvec,\ellhatvec}-3\eps V\geq -20\eps$.
Substituting this into the MWU bound gives
\[
    \frac1T\sum_{t=1}^T\ell_{i,C}^t\geq -22\eps
    \qquad\text{for all }i\in[n],\ C\in\{A,B\}.
\]

For the average proxy $\rhobar=\frac1T\sum_{t=1}^T\rho^t$,
convexity and~\cref{lem:improper-loss-expectations} now give
\[
    A_i(\rhobar)
    \leq \frac1T\sum_{t=1}^T A_i(\rho^t)
    \leq -\frac1T\sum_{t=1}^T\ell_{i,A}^t
    \leq 22\eps,
\]
and the same bound holds for $B_i(\rhobar)$.
\end{proof}

\begin{algorithm}[ht!]
\caption{Improper Proxy Construction via MWU}
\label{alg:improper-proxy}
\begin{algorithmic}[1]
\Require Sample access to $p$. Sample/query access to $h_1,\ldots,h_n$. Accuracy $0<\eps\leq 1/64$. Failure probability $\delta$.
\Ensure An implicit representation of the average proxy $\rhobar$.

\State $T\gets\left\lceil\frac{\log(2n/\delta)}{\eps^2}\right\rceil$ and $\eta\gets\eps$.
\State $W_{i,C}^1\gets 1$ for all $i\in[n]$, $C\in\{A,B\}$.
\For{$t=1,\ldots,T$}
    \State Normalize all $2n$ weights jointly to obtain $\Wtilvec^t$.
    \State $\Wtil_i^t\gets\Wtil_{i,A}^t+\Wtil_{i,B}^t$ for all $i\in[n]$.
    \State $a^t\gets\sum_i\Wtil_{i,A}^t$ and $\lambda^t\gets\max\{0,a^t-8\eps\}$.
    \State Implicitly form $\hmix^t$ and $\rho^t$ by storing the weights $(\Wtil_i^t)_i$ and level $\lambda^t$.
    \State Draw $X^t\sim\hmix^t$ and $Y^t\sim p$.
    \State Compute $r^t(X^t)$ and all losses $\hat\ell_{i,A}^t,\hat\ell_{i,B}^t$ as defined above.
    \For{$i\in[n]$, $C\in\{A,B\}$}
        \State $W_{i,C}^{t+1}\gets W_{i,C}^t\exp\bigl(-\eta\hat\ell_{i,C}^t+\eta^2(\hat\ell_{i,C}^t)^2\bigr)$.
    \EndFor
\EndFor

\State \Return weights $(\Wtil_i^t)_{i\in[n],\,t\in[T]}$ and quantiles $(\lambda^t)_{t\in[T]}$ which implicitly describe $\rhobar=\frac{1}{T}\sum_{t=1}^T\rho^t$.
\end{algorithmic}
\end{algorithm}

\subsection{Rejection Sampling}

\cref{alg:improper-proxy} maintains a weight for each of the
two constraints associated with every hypothesis. In each round, these weights determine the mixture and quantile proxy, and one sample from each of $\hmix^t$ and $p$ gives all the loss estimates. We store the combined hypothesis weights and quantile level from each round, which implicitly represent the average proxy $\rhobar=\frac1T\sum_{t=1}^T\rho^t$.

With the average proxy $\rhobar$ in hand, we can now construct a sampling procedure to draw samples from a distribution $q$ that is a $2\OPT + O(\eps)$ approximation to the target distribution $p$. \cref{alg:rejection-sampling} describes the rejection sampling procedure.
Note that we cannot simply normalize $\rhobar$ directly as we do not know its exact mass.

In each attempt, the algorithm first draws a round $t$ uniformly at random from $[T]$, draws a sample $X$ from the mixture $\hmix^t$, and accepts the sample with probability $\eps r^t(X)$, where $r^t(X)=\frac{\rho^t(X)}{\hmix^t(X)}$.
The algorithm repeats the process for $K=O(\eps^{-1}\log(1/\eps))$ attempts and returns the first accepted sample.
If no sample is accepted after $K$ attempts, the algorithm returns a sample from $h_1$.\footnote{In place of $h_1$, we could use any distribution over $\XX$. Since we can conveniently draw samples from $h_1$,  we choose it.}
Each attempt takes $O(n)$ time to compute $\rho^t(X)$ by \cref{lem:find-weighted-quantile}, thus the procedure runs in at most $O(nK)$ time.

In each attempt, the probability we accept a sample is 
\[
    \frac{1}{T}\sum_{t=1}^T \int\eps r^t(X) \hmix^t d\mu
    = \frac{1}{T}\sum_{t=1}^T \int\eps \rho^t d\mu
    = \eps m(\rhobar).
\]

On the other hand, since $\lambda^t\leq 1-8\eps$ and $r^t(X)=\frac{\rho^t(X)}{\hmix^t(X)}\leq \frac{1}{1-\lambda^t}$, we have that $\eps r^t(X) \leq \frac{\eps}{8\eps} = \frac{1}{8}$.
So the probability that we accept a sample in each attempt is at most $1/8$, i.e., $\eps m(\rhobar)\leq 1/8$. 
The rejection sampling is thus well-defined and always terminates.
For every sample $x$, the density of the procedure output is
\begin{align*}
    q(x)
    =\sum_{k=0}^{K-1}(1-\eps m(\rhobar))^k \eps m(\rhobar) \frac{\rhobar(x)}{m(\rhobar)}+(1-\eps m(\rhobar))^K h_1(x),
\end{align*}
where the first sum corresponds to the probability that we accept a sample in the $(k+1)$-th attempt and the second term corresponds to the probability that we do not accept any sample after $K$ attempts and return a sample from $h_1$.
Let $f=(1-\eps m(\rhobar))^K>0$, the output distribution $q$ can be written as\footnote{note that we can assume $m(\rhobar) > 0$ since otherwise $q = h_1$.} 
\[
    q=(1-f)\frac{\rhobar}{m(\rhobar)}+f h_1.
\]
Therefore, the generalized TV distance between $\rhobar$ and $q$ satisfies the following lemma.
\begin{lemma}
    \label{lem:rejection-sampling}
    The output distribution $q$ satisfies 
    \[
        \TV{\rhobar}{q}\leq \frac{\abs{m(\rhobar)-1}}{2}+\eps.
    \]
\end{lemma}
\begin{proof}[Proof of \cref{lem:rejection-sampling}]
    \begin{align*}
    \TV{\rhobar}{q}
    &= \frac{1}{2}\int \abs{\left(1-\frac{1-f}{m(\rhobar)}\right)\rhobar-f h_1} d\mu\\
    &\leq \frac{1}{2}\int \abs{1-\frac{1-f}{m(\rhobar)}}\rhobar+f h_1 d\mu\\
    &=\frac{\abs{m(\rhobar)-1+f}+f}{2}.
\end{align*}
If $m(\rhobar)\geq 1$, then $m(\rhobar)-1+f> 0$. By the choice of $K$, we have $f\leq (1-\eps)^K\leq \eps$, and thus $\frac{\abs{m(\rhobar)-1+f}+f}{2}\leq \frac{m(\rhobar)-1}{2}+\eps$.

If $0\leq m(\rhobar)<1$ and $m(\rhobar)-1+f\leq 0$, then $\frac{\abs{m(\rhobar)-1+f}+f}{2}=\frac{1-m(\rhobar)}{2}$.

Noting that the function $g(x)=(1-\eps x)^K$ is convex on $[0,1]$, if $0\leq m(\rhobar)<1$ and $m(\rhobar)-1+f> 0$, we have 
\begin{align*}
    f
    &=g(m(\rhobar))\\
    &\leq (1-m(\rhobar))g(0)+m(\rhobar)g(1)\\
    &=1-m(\rhobar)+m(\rhobar)(1-\eps)^K\\
    &\leq 1-m(\rhobar)+\eps,
\end{align*}
where the last inequality uses $m(\rhobar)<1$ and the choice of $K$. It follows that $\frac{\abs{m(\rhobar)-1+f}+f}{2}=\frac{m(\rhobar)-1}{2}+f\leq \frac{1-m(\rhobar)}{2}+\eps$.

Combining the above three cases concludes the proof.
\end{proof}

\begin{algorithm}[ht!]
\caption{Rejection Sampling}
\label{alg:rejection-sampling}
\begin{algorithmic}[1]
\Require Sample/query access to $h_1, \ldots, h_n$. Accuracy $\eps$. Intermediate computations of \cref{alg:improper-proxy}.
\Ensure An element $x\in \XX$.

\State $K \gets \lceil\frac{\log(1/\eps)}{\eps}\rceil$.
\For{$k = 1, \ldots, K$}
    \State Draw $t\sim \text{Unif}([T])$. \Comment{$T$ is the number of rounds in \cref{alg:improper-proxy}}.
    \State Draw $X\sim \hmix^t$.
    \State Draw $U\sim \text{Unif}([0,1])$.
    \If{$U\leq \eps r^t(X)$} \Comment{$r^t(X)=\frac{\rho^t(X)}{\hmix^t(X)}$}.
        \State \Return $X$.
    \EndIf
\EndFor
\State \Return $X\sim h_1$.
\end{algorithmic}
\end{algorithm}

\subsection{Full Algorithm}

\improper*
\begin{proof}[Proof of \cref{thm:improper}]
    Conditioned on the event of \cref{thm:improper-proxy}, with probability at least $1-\delta$, we have $A_i(\rhobar),B_i(\rhobar)\leq 22\eps$ for all $i\in [n]$.
    By the definitions of these constraints, this also implies that for all $i\in [n]$,
    \[
    \TV{h_i}{\rhobar}+\frac{\abs{m(\rhobar)-1}}{2}\leq \TV{h_i}{p}+22\eps.
    \]
    Combining this with \cref{lem:rejection-sampling} and triangle inequality gives
    \begin{align*}
        \TV{q}{p}
        &\leq \TV{q}{\rhobar}+\TV{\rhobar}{p}\\
        &\leq \frac{\abs{m(\rhobar)-1}}{2}+\eps +\TV{\rhobar}{\hstar}+\TV{\hstar}{p}\\
        &\leq 2\TV{\hstar}{p}+23\eps\\
        &\leq 2\OPT+23\eps.
    \end{align*}
    Rescaling parameters by a constant factor gives the desired bound.

    Each round of \cref{alg:improper-proxy} uses one sample from $p$ and runs in $O(n)$ time. Thus the algorithm uses $T=O(\eps^{-2}\log \p{n / \delta})$ samples and runs in $O(nT)=O(n\eps^{-2}\log \p{n / \delta})$ time. 
    As stated above, each sample generated by rejection sampling takes $O(n\eps^{-1}\log(1/\eps))$ time and requires no additional samples from $p$.
\end{proof}

%% file: appendix/ai.tex
The technical details of the algorithms and analyses presented in this work are the product of OpenAI's GPT-6 Astra.
The authors have asked about improvements in the proper, mixtures, and improper cases to various AI models throughout the year 2026.
In September 2026, the AI, with minimal human interaction, produced versions of the main theorems presented here.
Over several iterations, the authors asked the AI to produce various versions of the main theorems in order to understand which ingredients were necessary for the result and in hopes of simplifying the proofs.
Then, the authors met together to digest these proofs.
The presentation given in this paper is based on the authors' interpretation of these results. In writing this paper, the AI was used to give feedback on intermediate drafts and to generate figures.

%% file: appendix/find_weighted_quantile.tex
The median-of-medians algorithm \cite{blum1973time} finds the $k$-th smallest of $n$ values in deterministic $O(n)$ time, without sorting all the values.
We can adapt this algorithm to find any weighted quantile of $n$ values with positive weights in $O(n)$ time, without sorting all the values, as shown below. 

\begin{lemma}
\label{lem:find-weighted-quantile}
Given real values $v_1,\ldots,v_n$ with positive weights $w_1,\ldots,w_n$, satisfying $\sum_{i=1}^n w_i=1$, the smallest input value whose cumulative weight is at least $\lambda\in[0,1]$ can be found deterministically in $O(n)$ worst-case time.
\end{lemma}

\begin{proof}
When $\lambda$ is 0 or 1, trivially return $\min_i v_i$ or $\max_i v_i$. Both cases take $O(n)$ time. 
Assume $0<\lambda<1$ from now on.  Initialize an active set $A=\{1,\ldots,n\}$ and a residual target $\tau=\lambda$.
Use the median-of-medians algorithm to select the ordinary median of the active values, i.e., find the $\lceil |A|/2\rceil$-th smallest value.
Write $z$ for its value, scan the active set and partition $A$ into
\[
  A_< =\{i\in A:v_i<z\},\qquad
  A_= =\{i\in A:v_i=z\},\qquad
  A_> =\{i\in A:v_i>z\},
\]
and compute $W_L=\sum_{i\in A_<}w_i$ and $W_E=\sum_{i\in A_=}w_i$.
Apply the following rules:
\begin{enumerate}
  \item If $\tau\leq W_L$, retain $A_<$ and leave $\tau$ unchanged.
  \item If $W_L<\tau\leq W_L+W_E$, return $z$.
  \item If $\tau>W_L+W_E$, retain $A_>$ and replace $\tau$ by $\tau-W_L-W_E$.
\end{enumerate}
These rules ensure that the active set always contains the smallest value whose cumulative weight is at least $\lambda$.
Since $z$ represents the median value of the active set, each nonterminal step at least halves the active-set size, including in the presence of ties.
Thus the procedure terminates after at most $O(\log n)$ steps.
Finding the median, computing the cumulative weights, and partitioning take $O(|A|)$ operations per step, for a total of $O(n)+O(n/2)+O(n/4)+\cdots=O(n),$ which is the desired worst-case bound.
\end{proof}

%% file: appendix/missing_proofs.tex
\subsection{Proof of First-Order Stochastic MWU}
\begin{proof}[Proof of \cref{thm:mwu-stochastic}]
We will separately prove the two guarantees of the theorem statement.
\paragraph{Regret Bound}
Consider the contribution to the regret for item $i$ at time $t$ measured by the stochastic loss:
\[
\widehat{x_i^t} = \dotp{\Wtilvec^{t}, \ellhatvec^t} - \hat{\ell_i^t}.
\]
Since $\Wtil_j^{t}$ are normalized, $\sum_{j=1}^n \Wtil_j^{t} = 1$.
Recall that $\hat{\ell_i^t}$ have range upper bounded by $B_0$.
By \cref{thm:mwu}, for some constant $C'$,
\[
\frac{1}{T} \sum_{t=1}^T \widehat{x_i^t}
\leq
C' \p{\frac{\log n}{\eta T} + \eta B_0^2}.
\]

However, \cref{thm:mwu-stochastic} is concerned with bounding regret relative to $\ell_i^t$ rather than $\hat{\ell_i^t}$.
Note that
\[
\frac{1}{T} \sum_{t=1}^T \p{\dotp{\Wtilvec^{t}, \ellhatvec^t} - \ell_i^t}
=
\frac{1}{T} \sum_{t=1}^T \p{\widehat{x_i^t} + \p{\hat{\ell_i^t} - \ell_i^t}}.
\]
By \cref{lem:azuma} with $a = B_0\sqrt{T \log(4n/\delta)}$,
\[
\Pr{\sum_{t=1}^T \p{\hat{\ell_i^t} - \ell_i^t} \geq a} \leq 2\exp\p{-2\log(4n/\delta)} \leq \delta / 2n.
\]

Union bounding over all $i \in [n]$, the following holds with probability $1 - \frac{\delta}{2}$:
\begin{align*}
\frac{1}{T} \sum_{t=1}^T \dotp{\Wtilvec^{t}, \ellhatvec^t} - \ell_i^t
&\leq
C' \p{\frac{\log n}{\eta T} + \eta B_0^2} 
+ \frac{a}{T}\\
&\leq
C' \p{\frac{\log n}{\eta T} + \eta B_0^2} 
+ B_0 \sqrt{\frac{\log(4n/\delta)}{T}}.
\end{align*}

\paragraph{Auxiliary Statistics}
The deviation bound on the auxiliary statistics follows immediately from the Azuma-Hoeffding bound (\cref{lem:azuma}) using the boundedness of the statistics $\widehat{y_j^t}$ and union bounding over all $k$ statistics such that the failure probability of any statistic exceeding its deviation bound is at most $\delta/2$.

Then, choosing $C$ appropriately and union bounding over the two $\delta/2$ failure probabilities completes the proof.
\end{proof}

\subsection{Proof of Second-Order Stochastic MWU}
\begin{proof}[Proof of \cref{thm:mwu-second-order}]
Define the total weight in round $t$ as $\Phi_t=\sum_{j=1}^N W_j^t$.
The update and normalization rules imply
\begin{align*}
    \frac{\Phi_{t+1}}{\Phi_t}
    &=\sum_{j=1}^N\Wtil_j^t
      \exp\left(-\eta\hat\ell_j^t+\eta^2(\hat\ell_j^t)^2\right)\\
    &\leq 1-\eta \dotp{\Wtilvec^t,\ellhatvec^t}+3\eta^2\sum_{j=1}^N\Wtil_j^t(\hat\ell_j^t)^2,
\end{align*}
where the inequality follows from the assumption $|\eta\hat\ell_j^t|\leq 1/4$ and the fact that $e^{-x+x^2}\leq 1-x+3x^2$ for $|x|\leq 1/4$. Moreover, the RHS of the inequality is at least $3/4$ by the same assumption. 
Taking logarithms, using $\log(1+x)\leq x$ for $x>-1$, and summing over rounds,
we obtain
\[
    \log\frac{\Phi_{T+1}}{\Phi_1}
    \leq -\eta\sum_{t=1}^T \dotp{\Wtilvec^t,\ellhatvec^t}+3\eta^2\sum_{t=1}^T \sum_{j=1}^N\Wtil_j^t(\hat\ell_j^t)^2.
\]
On the other hand, $\Phi_1=N$ and $\Phi_{T+1}\geq W_i^{T+1}=\exp\left(\sum_{t=1}^T (-\eta\hat\ell_i^t+\eta^2(\hat\ell_i^t)^2)\right)$,
so for every $i\in[N]$,
\[
    \log\frac{\Phi_{T+1}}{\Phi_1}
    \geq -\eta\sum_{t=1}^T\hat\ell_i^t+\eta^2\sum_{t=1}^T(\hat\ell_i^t)^2-\log N.
\]
Combining the lower and upper bounds and dividing by $\eta$ gives
the deterministic bound
\begin{equation}\label{eq:second-order-empirical-regret}
    \sum_{t=1}^T\left(\dotp{\Wtilvec^t,\ellhatvec^t}-\hat\ell_i^t\right)
    \leq \frac{\log N}{\eta}
       +3\eta\sum_{t=1}^T \sum_{j=1}^N\Wtil_j^t(\hat\ell_j^t)^2-\eta \sum_{t=1}^T(\hat\ell_i^t)^2.
\end{equation}

To pass from the empirical losses to the expected losses, fix an index $i$ and define, for
$t=0,\ldots,T$,
\[
    Z_{i,t}
    =\exp\left(
        \eta\sum_{k=1}^t(\hat\ell_i^k-\ell_i^k)
        -\eta^2\sum_{k=1}^t(\hat\ell_i^k)^2
    \right),
    \qquad Z_{i,0}=1.
\]
Since $\ell_i^t=\Ex[t]{\hat\ell_i^t}$, we have
\begin{align*}
    \Ex[t]{\frac{Z_{i,t}}{Z_{i,t-1}}}
    &=\Ex[t]{e^{(\eta\hat\ell_i^t-\eta\ell_i^t)-\eta^2(\hat\ell_i^t)^2}}\\
    &=e^{-\eta\ell_i^t}
      \Ex[t]{e^{\eta\hat\ell_i^t-\eta^2(\hat\ell_i^t)^2}}\\
    &\leq e^{-\eta\ell_i^t}
      \Ex[t]{1+\eta\hat\ell_i^t}\\
    &=e^{-\eta\ell_i^t}(1+\eta\ell_i^t)\\
    &\leq 1,
\end{align*}
where the first inequality follows from the assumption $|\eta\hat\ell_j^t|\leq 1/4$ and the fact that $e^{x-x^2}\leq 1+x$ for $|x|\leq 1/4$, the second inequality follows from the fact that $1+x\leq e^x$.
Since $Z_{i,t-1}$ is fixed by the history before round $t$, this gives $\Ex[t]{Z_{i,t}}\leq Z_{i,t-1}$. 
Note that $Z_{i,0}=1$, using the inequality iteratively gives $\Ex{Z_{i,T}}\leq \Ex{\Ex[T]{Z_{i,T}}}\leq \Ex{Z_{i,T-1}}\leq \cdots \leq \Ex{Z_{i,0}} = 1$.
Markov's inequality then gives
\[
    \Pr{Z_{i,T}\geq N/\delta}\leq \delta/N.
\]
A union bound over all $N$ indices therefore gives, with probability
at least $1-\delta$, simultaneously for every $i\in[N]$,
\begin{equation}\label{eq:second-order-loss-concentration}
    \sum_{t=1}^T(\hat\ell_i^t-\ell_i^t)
    \leq \eta \sum_{t=1}^T(\hat\ell_i^t)^2+\frac{\log(N/\delta)}{\eta}.
\end{equation}

On this event, adding~\eqref{eq:second-order-empirical-regret}
and~\eqref{eq:second-order-loss-concentration} gives
\[
    \sum_{t=1}^T(\dotp{\Wtilvec^t,\ellhatvec^t}-\ell_i^t)
    \leq \frac{\log N+\log(N/\delta)}{\eta}
       +3\eta\sum_{t=1}^T \sum_{j=1}^N\Wtil_j^t(\hat\ell_j^t)^2.
\]
Dividing by $T$ concludes the proof.
\end{proof}